\documentclass[twocolumn,prd]{revtex4-2}
\usepackage{graphicx}%
\usepackage{dcolumn}%
\usepackage{multirow}%
\usepackage{amsmath,amsthm,amssymb}
\usepackage{xcolor}
\usepackage{hyperref}

\def\pdt{\partial_t}
\def\pdr{\partial_r}
\def\pdu{\partial_u}
\def\pdtt{\partial_{t,t}}

\def\pdrr{\partial_{r,r}}

\def\krr{K^r_{\,\,\,r}}
\def\kuu{K^u_{\,\,\,u}}
\def\kff{K^\varphi_{\,\,\,\varphi}}
\def\br{\beta^r}
\def\bu{\beta^u}

\def\hatkru{\hat{K}^r_{\,\,\,u}}

\def\tildeta{\tilde{\eta}}

\def\tildbu{\tilde{\beta}^u}

\def\gl{\tilde{g}^{(\ell)}}
\def\hi{{}^{(i)}h}
\def\hil{{}^{(i)}\tilde{h}^{(\ell)}}
\def\hhil{{}^{(i)}\hat{h}^{(\ell)}}
\def\hhilzero{{}^{(i)}\hat{h}^{(\ell=0)}}
\def\hhtwolzero{{}^{(2)}\hat{h}^{(\ell=0)}}

\def\Qil{{}^{(i)}\mathcal{Q}^{(\ell)}}
\def\Qtwotwo{{}^{(2)}\mathcal{Q}^{(\ell=2)}}
\def\Qtwofour{{}^{(2)}\mathcal{Q}^{(\ell=4)}}
\def\Qthreetwo{{}^{(3)}\mathcal{Q}^{(\ell=2)}}
\def\Qthreefour{{}^{(3)}\mathcal{Q}^{(\ell=4)}}
\def\Qthreesix{{}^{(3)}\mathcal{Q}^{(\ell=6)}}
\def\SEil{{}^{(i)}S^{(\ell)}}
\def\SEilzero{{}^{(i)}S^{(\ell=0)}}

\def\qone{{}^{(1)}q}
\def\qtwo{{}^{(2)}q}
\def\qthree{{}^{(3)}q}

\def\Phiil{{}^{(i)}\Phi_{\ell}}
\def\Phikl{{}^{(k)}\Phi_{\ell}}
\def\Philres{\Phi_{\ell}^{(res)}}
\def\Philtwores{\Phi_{\ell=2}^{(res)}}
\def\Phionel{{}^{(1)}\Phi_{\ell}}
\def\Phitwol{{}^{(2)}\Phi_{\ell}}
\def\Phithreel{{}^{(3)}\Phi_{\ell}}
\def\Phionetwo{{}^{(1)}\Phi_2}
\def\Philnum{\Phi_{\ell}^{(num)}}
\def\dotPhiil{{}^{(i)}\dot\Phi_{\ell}}
\def\dotPhikl{{}^{(k)}\dot\Phi_{\ell}}

\def\dotPhilres{\dot\Phi_{\ell}^{(res)}}
\def\dotPhionetwo{{}^{(1)}\dot\Phi_{\ell=2}}
\def\Sil{{}^{(i)}\mathcal{S}_{\ell}}
\def\Stwol{{}^{(2)}\mathcal{S}_{\ell}}
\def\Stwo{{}^{(2)}\mathcal{S}}
\def\xil{\tilde{\xi}^{(\ell)}}
\def\xiil{{}^{(i)}\tilde{\xi}^{(\ell)}}
\def\xionezero{{}^{(1)}\tilde{\xi}^{(\ell=0)}}
\def\xionetwo{{}^{(1)}\tilde{\xi}^{(\ell=2)}}
\def\xitwozero{{}^{(2)}\tilde{\xi}^{(\ell=0)}}
\def\xitwotwo{{}^{(2)}\tilde{\xi}^{(\ell=2)}}
\def\xitwofour{{}^{(2)}\tilde{\xi}^{(\ell=4)}}

\def\xithreetwo{{}^{(3)}\tilde{\xi}^{(\ell=2)}}
\def\xithreefour{{}^{(3)}\tilde{\xi}^{(\ell=4)}}
\def\xithreesix{{}^{(3)}\tilde{\xi}^{(\ell=6)}}
\def\honezero{{}^{(1)}\tilde{h}^{(\ell=0)}}
\def\honetwo{{}^{(1)}\tilde{h}^{(\ell=2)}}

\def\xiltwo{\tilde{\xi}^{(\ell=2)}}

\def\xilzero{\tilde{\xi}^{(\ell=0)}}
\def\cltwo{c^{(\ell=2)}}

\def\ub{\bar{u}}
\def\vb{\bar{v}}

\DeclareMathAlphabet{\mathpzc}{OT1}{pzc}{m}{it}
\DeclareMathOperator{\erf}{erf}
\DeclareMathOperator{\Ei}{Ei}

\begin{document}

\title{Nonlinear gravitational tails}

\author{Andrzej Rostworowski}
\email{andrzej.rostworowski@uj.edu.pl}
\affiliation{Institute of Theoretical Physics, Jagiellonian University, ul. S. Łojasiewicza 11, 30-348 Krak\'ow, Poland}

\begin{abstract}
We study the evolution of axisymmetric, \emph{twist-free} gravitational perturbations and their relaxation to Minkowski spacetime. We show that second-order gravitational tails are absent for quadrupole ($\ell=2$) and hexadecapole ($\ell=4$) seeds and for their coupling, with arbitrary radial profiles: the tail-relevant part of the second-order source (for all multipoles it generates) is the wave operator acting on a function localized near the light cone, so that the leading and all subleading contributions to the tail cancel. Nonlinear gravitational tails first appear at third order, and we predict their spacetime dependence up to multiplicative factors, which are the only trace of the initial data. We point out that initial data of noncompact support produce tail mimickers, i.e., late-time power-law decays with exactly the spacetime dependence of tails; thus, the identification of a nonlinear tail requires initial data that are precise to the corresponding order of the perturbative expansion. We construct initial data that are third-order precise and find the third-order tail in numerical simulations, consistent with its predicted spacetime dependence. Similar nonlinear gravitational tails, as well as tail mimickers, should also be present on black hole backgrounds and may contribute to recently reported discrepancies between numerical simulations and linear, Price-type tails.
\end{abstract}
\maketitle

\section{Introduction}
Understanding how a dynamical system attains its equilibrium state has always been a central question in theoretical physics. For the gravitational field, as described by the vacuum Einstein equations (EE) with zero cosmological constant, the natural candidates for the end state of the evolution are Minkowski spacetime (MS), if the entire initial perturbation is radiated away, or black hole (BH) spacetimes, if a fraction of the perturbation undergoes gravitational collapse (or a BH is already present in the initial data). The relaxation to a BH was first understood by studying the linearized EE around the Schwarzschild BH \cite{Regge:1957td, Zerilli:1970se}, which led to the discovery of exponentially damped oscillations $e^{-i \omega t}$ with $\omega = \Omega - i \Gamma$, $\Omega,\Gamma \in \mathbb{R}$, called quasinormal modes (QNMs), that are subsequently overtaken by a polynomial decay, called a tail. The linearized equations precisely predict both $\Omega$ and $\Gamma$ for QNMs \cite{Leaver:1985ax, Nollert:1992ifk} and the polynomial decay rate of the tail \cite{Price:1971fb}.

While QNMs are intimately related to the existence of a BH horizon, and thus are absent in the relaxation to MS, a tail was shown to exist also in this case \cite{Gundlach:1993tn}. However, in contrast to the BH case, where the Regge-Wheeler and Zerilli potentials produce a linear contribution to the tail, the tail present on MS is a genuinely nonlinear effect \cite{Bizon:2008iz}. Although it is natural to expect an analogous nonlinear contribution to the tail also for BH spacetimes, this fact has been somewhat overlooked (see, however, Ref.~\cite{Okuzumi:2008ej} for an early study of a second-order tail on the Schwarzschild background in a toy model setting), probably because linear and nonlinear tails have the same decay rates for the spherically symmetric, self-gravitating massless scalar field, a matter model studied extensively in $3+1$ dimensions \cite{Marsa:1996fa, Iriondo:2001ig}.\footnote{The existence of a nonlinear tail for a self-gravitating massless scalar field should be clearly visible in $5+1$ and higher even-dimensional spacetimes, where, due to some extra cancellations, the nonlinear tail is expected to decay much more slowly than an analogue of the linear Price tail \cite{Bizon:2007vr, Bizon:2008iz} (see also A.~Rostworowski and P.~Ryka{\l}a, \textit{in preparation}).} In fact, the first intuitions about the tail phase in the relaxation to MS were shaped by studying gravitating matter models in spherical symmetry, where the dynamics of the gravitational field itself is switched off \cite{Gundlach:1993tn}.

Owing to recent advances in numerical relativity, it is now possible to study late-time tails numerically in fully nonlinear evolutions of merging black holes \cite{Ma:2024hzq,DeAmicis:2024eoy}. These works report some discrepancies between Price's linear prediction and the decay rates actually observed in the simulations. To better understand the source of these discrepancies and their possible nonlinear origin, we propose to study the relaxation to MS, where nonlinearities are the only possible source of the tail. We argue that a precise definition of a tail itself is possible only within a perturbative approach and that a proper identification of a tail requires adequate control over the initial data. Thus, it is crucial not only to predict the decay rates analytically (a subject that has attracted a lot of attention recently \cite{Cardoso:2024jme, Ling:2025wfv, Kehagias:2025xzm}), but also to interpret the outcome of the numerical evolution of EE in terms of a perturbative expansion around the final end state. We also note that there are recent rigorous mathematical results that prove that decay rates can be slower than those given by linear Price tail \cite{luk2024latetimetailwaves, gajic2025linearnonlinearlatetimetails}, in particular in dynamical settings (for an early observation of this fact see also \cite{Bizon:2009wp}).

In this paper, we follow this approach for twist-free, axisymmetric perturbations of MS with small (dispersive) initial amplitudes, within the Abrahams-Evans ansatz \cite{Abrahams:1992ib}. We show that the second-order gravitational tail is absent for quadrupole ($\ell=2$) and hexadecapole ($\ell=4$) seeds and for their coupling, with arbitrary radial profiles, so that one has to go to the third order of the perturbative expansion to find the nonlinear gravitational tail. We provide one-parameter spacetime formulae to fit the numerically observed tails, from which the leading-order behavior at both null and timelike infinity can be readily extracted; this single free parameter (the amplitude) is the only trace of the initial data. We back our analytical predictions with numerical evolution of a family of initial data that are third-order precise with respect to the perturbative expansion. We expect our one-parameter formulae for gravitational tails to be useful also for fitting the tails observed in numerical simulations of the relaxation of distorted BHs.

The paper is organized as follows. In Sec.~\ref{sec:ansatz} we introduce the twist-free axisymmetric ansatz. In Sec.~\ref{sec:pert} we summarize the perturbative expansion of vacuum EE around MS in axial symmetry and the gauge-invariant extraction of the master scalars from the metric. In Sec.~\ref{sec:tails} we define nonlinear gravitational tails, collect the analytical tools for computing them, show that second-order tails vanish, and discuss tail mimickers arising from noncompactly supported initial data. In Sec.~\ref{sec:BrillTails} we construct third-order precise Brill initial data for a quadrupole seed and compare our analytical predictions with numerical simulations. We conclude in Sec.~\ref{sec:conclusions}. The proof of a key identity used in Sec.~\ref{sec:tails} is given in Appendix~\ref{app:Mcontiguous}, the second-order sources for an $\ell=4$ seed in Appendix~\ref{app:l4seed}, and the details of the construction of the third-order precise initial data for the $\ell=2$ quadrupole in Appendix~\ref{app:3rdOID}. We warn the reader that, for compatibility with the notation of our previous works, the symbol $\eta$ denotes a metric function (Secs.~\ref{sec:ansatz}, \ref{sec:BrillTails}), the Minkowski metric $\eta_{\mu\nu}$ (Sec.~\ref{sec:pert}), and an outgoing null coordinate (Sec.~\ref{sec:tails} and Appendix~\ref{app:Mcontiguous}); similarly, $\xi$ denotes gauge vector fields (Secs.~\ref{sec:pert}, \ref{sec:BrillTails} and Appendices~\ref{app:l4seed}, \ref{app:3rdOID}) and an ingoing null coordinate (Sec.~\ref{sec:tails} and Appendix~\ref{app:Mcontiguous}).

\section{Twist-free, axisymmetric perturbations of Minkowski spacetime}
\label{sec:ansatz}
To study the relaxation to MS in a relatively simple setting, we assume axial symmetry and use quasi-isotropic spherical-polar coordinates, with the simplifying assumption that the Killing vector generating the axial symmetry is hypersurface orthogonal (the so-called \textit{twist-free} ansatz). This results in a line element of the form \cite{Abrahams:1992ib}
\begin{align}
\label{eq:LineElement}
ds^2&= -\alpha^2 dt^2 + \phi^4 \left[ e^{2 \eta/3} \left(dr+\br dt\right)^2  \right.
\\
& \left. + e^{2 \eta/3} \frac{r^2}{1-u^2} \left(du + \bu dt\right)^2 + e^{-4 \eta/3} r^2 \left(1-u^2\right) d\varphi^2 \right] \, ,
\nonumber
\end{align}
where $0\leq r < \infty$ is the radial coordinate and $1 \geq u= \cos \theta \geq -1$ is the angular coordinate (which we use instead of the polar angle $\theta$). All five metric functions ($\eta$, $\phi$, $\alpha$, $\br$, $\bu$) are functions of $(t,r,u)$. The line element (\ref{eq:LineElement}) was famously used to study critical phenomena in vacuum gravitational collapse \cite{Abrahams:1993wa}, but here we focus on the Cauchy evolution of small (dispersive) initial data. The ansatz (\ref{eq:LineElement}) provides a consistent truncation to the polar sector of perturbations, with $\eta$ being the only (polar) gravitational degree of freedom. With the additional maximal slicing condition, $\krr+\kuu+\kff=0$, the system is amenable to a fully constrained evolution (see Sec.~II, and in particular Eqs.~(3)--(15), of Ref.~\cite{Rostworowski:2025hvj} for the numerical scheme and a discussion of initial data).\footnote{Note the redefinition of the shift component $\bu$, which results in the redefinition $\tildbu = \bu/\left(1-u^2\right)$ with respect to Eqs.~(1) and (7) of Ref.~\cite{Rostworowski:2025hvj}.} Recall that free initial data can be prescribed for $\tildeta= \eta/\left(1-u^2 \right)$ and for one component of the rescaled extrinsic curvature $\phi^6 K^i_{\,\,j}$.

We wish to quantify the relaxation to MS of small initial data prepared within the ansatz (\ref{eq:LineElement}). Since, to the best of our knowledge, there is no definition of a gravitational tail that does not resort to a perturbative expansion around the final end state (a BH or, in our case, MS), we start with a discussion of polar perturbations in axial symmetry.

\section{Polar perturbations of Minkowski spacetime in axial symmetry}
\label{sec:pert}
The general scheme for a perturbative expansion up to arbitrarily high order around spherically symmetric solutions of vacuum EE was given in Ref.~\cite{Rostworowski:2017ruj}. Here we summarize these results adapted to the MS background, generalizing the linear case discussed in Ref.~\cite{Rostworowski:2025hvj}. We search for solutions of vacuum EE in the form
\begin{equation}
\label{eq:pertExpansion}
g_{\mu\nu} = \eta_{\mu\nu} + \sum_{1 \leq i} \epsilon^i \, \hi_{\mu\nu}  \,,
\end{equation}
where $ \eta_{\mu\nu}$ is the Minkowski metric, and the metric $g_{\mu\nu}$, with the infinite sum truncated at a finite order $\epsilon^k$, solves vacuum EE, $R_{\mu\nu}=0$, up to this order. Obviously, the terms $\hi_{\mu\nu}$ can be fixed only up to gauge transformations generated by gauge vector fields ${}^{(k)}\xi_\mu$, with $1 \leq k \leq i$. In particular, $\hi_{\mu\nu}$ and $\hi_{\mu\nu} - \bar{\nabla}_\mu {}^{(i)}\xi_\nu - \bar{\nabla}_\nu {}^{(i)}\xi_\mu$, with an arbitrary gauge vector $ {}^{(i)}\xi_\mu$, represent the same solution (here $\bar{\nabla}$ is the connection of the background MS metric). In axial symmetry, it is useful to expand the polar components of the metric perturbations $\hi_{\mu\nu}$ (in general, of any symmetric tensor) as follows \cite{Nollert:1999ji,Rostworowski:2017ruj} (we use the standard spherical-polar coordinates $(t,r,u=\cos\theta,\varphi)$, in which the line element reads $ds^2_{MS} = -dt^2 + dr^2 + r^2\left[du^2/\left( 1 - u^2 \right) + \left( 1 - u^2 \right) d\varphi^2 \right]$):
\begin{align}
\label{eq:polarT_ab}
\hi_{ab}(t,r,u) = & \sum_{0 \leq \ell} \hil_{ab} (t,r) P_{\ell}(u), \quad a,b=t\,,r \, ,
\\
\label{eq:polarT_a2}
\hi_{au}(t,r,u) = & \sum_{1 \leq \ell} \hil_{au} (t,r) \pdu P_{\ell}(u), \quad a=t\,,r \, ,
\end{align}
\begin{align}
&\frac{1}{2}\left( \left( 1-u^2 \right) \hi_{uu}(t,r,u) + \frac{\hi_{\varphi\varphi}(t,r,u)}{1-u^2}\right)
\nonumber\\
&=  \sum_{0 \leq \ell} \hil_{+} (t,r) P_{\ell}(u) \, ,
\label{eq:polarT+}
\\
&\frac{1}{2}\left( \left( 1-u^2 \right) \hi_{uu}(t,r,u) - \frac{\hi_{\varphi\varphi}(t,r,u)}{1-u^2}\right)
\nonumber\\
&= \sum_{2 \leq \ell} \hil_{-} (t,r) \left(-\ell(\ell+1) P_{\ell}(u) + 2 u \pdu P_{\ell}(u)\right) \, ,
\label{eq:polarT-}
\end{align}
and to expand the polar components of a (gauge) vector as
\begin{align}
\label{eq:polarV_a}
{}^{(i)}\xi_{a}(t,r,u) = & \sum_{0 \leq \ell}{}^{(i)}\xil_a (t,r) P_{\ell}(u), \quad a = t\,,r \, ,
\end{align}
\begin{align}
\label{eq:polarV_2}
{}^{(i)}\xi_{u}(t,r,u) = & \sum_{1 \leq \ell} {}^{(i)}\xil_u (t,r) \pdu P_{\ell}(u) \, ,
\end{align}
where $P_{\ell}(u)$ are Legendre polynomials. Then the Einstein equations are solved by\footnote{See Eqs.~(22)--(28), (38)--(41), (36), and (37) of Ref.~\cite{Rostworowski:2017ruj}.}
\begin{align}
\label{eq:htt}
\hil_{tt} &= \hhil_{tt} + 2 \pdt \xiil_t + 4 \SEil_{-}  \,,
\\
\label{eq:hrr}
\hil_{rr} &= \hhil_{rr} + 2 \pdr \xiil_r \,,
\\
\hil_{tr} &=  \pdr \left( r \pdt \Phiil  \right) + \pdr \xiil_t + \pdt \xiil_r
\nonumber\\
& + r \pdt \Qil + 2 [r^2 / (\ell(\ell+1))] \SEil_{tr} \,,
\label{eq:htr}
\\
\hil_{+} &= r^2 \left(\pdr \Phiil + \frac{\ell(\ell+1)}{2 r} \Phiil + \Qil \right)
\nonumber\\
& + 2 r \xiil_r  - \ell(\ell+1) \xiil_u \,,
\label{eq:h+}
\\
\hil_{tu} &= \pdt \xiil_u + \xiil_t  \,,
\\
\hil_{ru} &= \xiil_r - \frac2r \xiil_u + \pdr \xiil_u \,,
\\
\label{eq:h-}
\hil_{-} &= \xiil_u \,.
\end{align}
The remaining quantities in Eqs.~(\ref{eq:htt})--(\ref{eq:h-}) are as follows:
\begin{align}
\label{eq:hDiag}
\hhil_{tt} &= \hhil_{rr}= \pdr \left( r \pdr \Phiil  \right)  - \frac{\ell(\ell+1)}{2 r} \Phiil
\nonumber\\
& + r \pdr \Qil - [\ell(\ell+1)/2-1] \Qil
\end{align}
for $\ell \geq 2 $ and
\begin{equation}
\pdr \left( r\, \hhilzero_{rr} \right) = \frac{r^2}{2} \left( \SEilzero_{rr} + \SEilzero_{tt} \right) + \SEilzero_{+} \,,
\label{eq:hhatl0rr}
\end{equation}
\begin{equation}
\pdr \left( {}^{(i)}\hat{h}^{(\ell=0)}_{tt} - {}^{(i)}\hat{h}^{(\ell=0)}_{rr} \right) = - r \left( \SEilzero_{rr} + \SEilzero_{tt} \right) \, ,
\label{eq:hl0tt}
\end{equation}
for the special monopole case ($\ell=0$) (we exclude the dipole, ${}^{(i)}\tilde{h}^{(\ell=1)}_{\mu\nu}$, from our consideration here). The functions $\Phiil=\Phiil(t,r)$ are (polar) master scalars that, for $\ell \geq 2$, satisfy an inhomogeneous scalar wave equation on the Minkowski background:
\begin{equation}
\label{eq:masterEq}
\pdtt \Phiil - \pdrr \Phiil + \frac{\ell(\ell+1)}{r^2} \Phiil = \Sil\,,
\end{equation}
and are identically zero for $\ell=0,1$.
The scalar source $\Sil$ in Eq.~(\ref{eq:masterEq}) and the nonlinear correction terms $\Qil$ in Eqs.~(\ref{eq:htr}), (\ref{eq:h+}), and (\ref{eq:hDiag}) are given by the (nonlinear) sources in the perturbative EE:
\begin{align}
\Sil &= \frac {4 r^2} {(\ell-1)\ell(\ell+1)(\ell+2)} \left[ \frac{1}{r} \left( \SEil_{rr} - \SEil_{tt} \right) \right.
\nonumber\\
& + \frac{(\ell-1)(\ell+2) - 2}{r^3} \SEil_{+} - 2 \pdr \left( \left. \SEil_{+} \right/ r^2 \right)
\nonumber\\
& - \left. \frac{2 \ell (\ell+1)}{r^2} \SEil_{ru} + \frac{(\ell-1)\ell(\ell+1)(\ell+2)}{r^3} \SEil_{-} \right] \, ,
\label{eq:scalarSource}
\\
\Qil &= -\frac{2 \left[ r^2\left( \SEil_{rr} + \SEil_{tt} \right) + 2 \SEil_{+}\right]}{\ell(\ell+1)[\ell(\ell+1) - 2]} \,,
\end{align}
while the sources $\SEil_{\mu\nu}$ are given by calculating the Ricci tensor for the metric (\ref{eq:pertExpansion}) with suitably truncated sums, i.e., ${}^{(j)}S^{(\ell)}_{\mu\nu}$ are obtained by evaluating
\begin{equation}
\label{eq:Sources}
\epsilon^j\, {}^{(j)}S_{\mu\nu} := -R_{\mu\nu} \left[ \eta_{\alpha\beta} + \sum_{1 \leq i<j} \epsilon^i \, \hi_{\alpha\beta} \right] \,,
\end{equation}
keeping only the $\mathcal{O}\left( \epsilon^j \right)$ part of its right-hand side and expanding the result into multipoles according to Eqs.~(\ref{eq:polarT_ab})--(\ref{eq:polarT-}). Obviously, the sources $\SEil_{\mu\nu}$ defined in this way are \emph{not} gauge invariant; they depend on the choices made for the gauge vector fields ${}^{(j)}\xi_{\alpha}$, with $1\leq j <i$. Nevertheless, this gauge freedom is fixed by casting the metric (\ref{eq:pertExpansion}) into a desired form, for example, that of the ansatz (\ref{eq:LineElement}). In the particular case of the line element (\ref{eq:LineElement}), where the $dr\,du$ term is absent, we must have
\begin{equation}
\label{eq:xilrGaugeCondition}
\xil_r = -\pdr \xil_u + \frac2r \xil_u \,, \qquad \ell \geq 1 \,.
\end{equation}
The general solution of the (homogeneous) master equations (\ref{eq:masterEq}) at linear order reads
\begin{align}
\Phionel & = \sum_{0\leq k \leq \ell} \left[ \frac{(2\ell - k)!}{k! \, (\ell-k)!} \frac{f_\ell^{(k)}(\ub)}{(2r)^{\ell-k}} \right.
\nonumber\\
& \hskip 1cm+ \left. (-1)^{\ell+k} \frac{(2\ell - k)!}{k! \, (\ell-k)!} \frac{g_\ell^{(k)}(\vb)}{(2r)^{\ell-k}} \right] \,,
\label{eq:Phi1}
\end{align}
where $\ub=t-r$ and $\vb=t+r$ are the outgoing and ingoing null coordinates, $f_\ell$ and $g_\ell$ are arbitrary profiles, $f_\ell^{(k)}(x) \equiv d^k/dx^k\, f_\ell(x)$, and similarly for $g_\ell^{(k)}(x)$. Regularity of the master scalars at the center ($r=0$) yields the conditions $g_\ell=-f_\ell$.

The linear differential maps (\ref{eq:htt})--(\ref{eq:h-}) define the metric components $\hil_{\mu\nu}$ in terms of the master scalars $\Phiil$ up to gauge transformations. Interestingly, these maps can be inverted to give $\Phiil$ in terms of $\hil_{\mu\nu}$. If we require such an inverse to be a first-order differential map containing only the spatial metric components and only their first-order radial derivatives,\footnote{Then $\Phiil$ and $\pdt \Phiil$ can be obtained from the first and the second fundamental forms corresponding to $\hil_{\mu\nu}$.} we get a unique solution:
\begin{align}
\Phiil &= \frac{2 r}{\ell(\ell+1)} \left[ \frac{\hil_{+}}{r^2} + \ell(\ell+1) \frac{\hil_{-}}{r^2} \right.
\nonumber\\
& + \left. \frac{2}{\ell(\ell+1) - 2} \left( \hil_{rr} - r \pdr \frac{\hil_{+}}{r^2} \right) \right] \,%
\label{eq:Phi_def}
\end{align}
(we assume $\hil_{ru}\equiv 0$ here, which is the case for the line element (\ref{eq:LineElement})). In the linear case, Eq.~(\ref{eq:Phi_def}) is the MS analogue of Moncrief's definition of the master scalar in the Schwarzschild BH case \cite{Moncrief:1974am}. The master scalar $\Phiil$ defined in this way is gauge invariant with respect to gauge transformations generated by ${}^{(j)}\xi_{\mu}$, with $i \leq j$. It is also worth noting that the nonlinear corrections $\Qil$ cancel out in Eq.~(\ref{eq:Phi_def}). Formula (\ref{eq:Phi_def}) will be crucial for a proper definition of nonlinear gravitational tails in the next section.

\section{Nonlinear gravitational tails}
\label{sec:tails}

\subsection{Definition of gravitational tails}
To quantify the relaxation to MS for given initial data in a fully nonlinear evolution governed by EE, we resort to Eq.~(\ref{eq:Phi_def}). Suppose that at $t=0$ the initial data are generated by Eqs.~(\ref{eq:pertExpansion})--(\ref{eq:Phi1}) with compactly supported profiles $f_{\ell}$ in Eq.~(\ref{eq:Phi1}), zero initial data for $\Phiil$ and $\dotPhiil$
for $1<i$, and some fixed value of $\epsilon$ in Eq.~(\ref{eq:pertExpansion}). Then, due to Huygens' principle in $3+1$ dimensions, $\Phionel$ vanishes for $t,\ub \rightarrow \infty$, and the tails of the $\ell$-multipoles can be defined as the leading-order terms in the sums $\sum_{1<i} \epsilon^i\,\Phiil$. Of course, it is not possible to construct such initial data in practice, as this would require evaluating Eq.~(\ref{eq:Sources}) up to arbitrarily high perturbative orders. On the other hand, suppose that we have a metric $g_{\mu\nu}$ given as a solution of a Cauchy problem for EE. We can use Eq.~(\ref{eq:Phi_def}) to extract
\begin{align}
\Philnum &:= \frac{2 r}{\ell(\ell+1)} \left[ \frac{\gl_{+}}{r^2} + \ell(\ell+1) \frac{\gl_{-}}{r^2} \right.
\nonumber\\
& + \left. \frac{2}{\ell(\ell+1) - 2} \left( \gl_{rr} - r \pdr \frac{\gl_{+}}{r^2} \right) \right] \,,
\label{eq:Philnum}
\end{align}
where $1<\ell$ and $\gl_{\mu\nu}$ are the coefficients of the multipole expansion (\ref{eq:htt})--(\ref{eq:h-}) of $g_{\mu\nu}$, and then define
\begin{equation}
\Philres:= \Philnum - \epsilon \, \Phionel  \,.
\label{eq:Philres}
\end{equation}
Formally, $\Philres = \sum_{1< i} \epsilon^{i} \, \Phiil$, but this is not practical either, because we do not know \emph{a priori} $\Phionel$ and the numerical value of $\epsilon$ in Eq.~(\ref{eq:Philres}).
However, in practice, we can
prepare a family of $\epsilon$-dependent initial data based on an arbitrary $\Phionel$ and zero initial data for $\Phikl, \,\, \dotPhikl$ for $1<k \leq i$, such that initially $\Philres = \mathcal{O} \left( \epsilon^{i+1} \right)$ and $\dotPhilres = \mathcal{O} \left( \epsilon^{i+1} \right)$. We call such initial data $i$th-order precise.
Then, we say that the $k$th-order gravitational tail is present
if $\Philres$ scales as $\epsilon^k$ (with $1 < k \leq i$) at null or timelike infinity. We will see in our numerical examples based on the ansatz (\ref{eq:LineElement}) that the construction of such initial data requires going beyond the linear approximation. If not enough care is taken to construct such $i$th-order precise initial data (for example, if we truncate the input for the initial data construction at the linear approximation), we generically get initial data that are only first-order precise, $\Philres = \mathcal{O} \left( \epsilon^2 \right)$; moreover, this residual has noncompact initial data (at least for spacetimes with a regular center, $r=0$) that can contaminate the tail asymptotics just by its free wave propagation; see Sec.~\ref{subsec:tailMimicker}.

\subsection{Some analytical tools for calculating tails on MS}
\label{subsec:tailTools}
We start by gathering some analytical tools used in the discussion of tails on MS. Let  $\Box_{(\ell)} = \pdt^2 - \pdr^2 - (2/r) \pdr + \ell(\ell+1) / r^2$. Then (cf. Eq.~(\ref{eq:masterEq}))
\begin{align}
\label{eq:NLl}
\Box_{(\ell)} \frac{\Phiil}{r} &= \frac1r \left(\pdt^2 \Phiil - \pdr^2 \Phiil + \frac{\ell(\ell+1)}{r^2} \Phiil \right)
\nonumber\\
&= \frac1r \, \Sil  \,.
\end{align}
The solution of $\Box_{(\ell)} \mathcal{F} = \mathcal{N} $ with zero initial data is given by the Duhamel formula:
\begin{equation}
\label{eq:duhamel}
\mathcal{F}(t,r)= \frac {1} {2 r} \int \limits_{0}^{t} d\tau \int
\limits_{|t-r-\tau|}^{t+r-\tau} P_{\ell}(\mu) \, \rho \,  \mathcal{N}(\tau,\rho) d\rho\,,
\end{equation}
where $P_{\ell}(\mu)$ is the Legendre polynomial of degree $\ell$ and
$\mu=(r^2+\rho^2-(t-\tau)^2)/2r\rho$ (note that $-1\leq \mu \leq 1$ within the integration range); see Fig.~1 of Ref.~\cite{Bizon:2007xa} for an illustration of the integration ranges. Changing the integration variables to the null coordinates $\eta=\tau-\rho$ and $\xi=\tau+\rho$%
, and applying this formula to Eq.~(\ref{eq:NLl}), we get:
\begin{equation}
\Phiil(t,r) = \frac {1} {4} \int \limits_{-\infty}^{\infty} d\eta \int
\limits_{t-r}^{t+r} P_{\ell}(\mu) \, \Sil(\tau, \rho) \, d\xi \,,
\label{eq:NLtail}
\end{equation}
where we have extended the integration over the null variable $\eta$ to the whole real line. This is valid under the assumption that $\Sil(\tau, \rho)$ is effectively nonzero only for small values of $|\eta|=|\tau-\rho|$. Now, once we expand the source $\Sil(\tau, \rho)$ in inverse powers of $\rho=(\xi-\eta)/2$, we can use the master tail formula (see the Appendix of Ref.~\cite{Bizon:2008ew} for its derivation)
\begin{align}
\int \limits_{t-r}^{t+r} d\xi \, \frac {P_{\ell} (\mu)} {(\xi-\eta)^{n}} &=  (-1)^\ell \frac
{2(n-2)^{\underline{\ell}}} {(2\ell+1)!!} \, \frac {r^{\ell+1}(t-\eta)^{n-\ell-2}} {[(t-\eta)^2 - r^2]^{n-1}}
\nonumber\\
& \hskip -1cm\times {}_2F_1\!\left( \frac {\ell+2-n} {2}, \, \frac {\ell+3-n} {2}; \, \ell + \frac{3}{2}; \, \frac {r^2} {(t - \eta)^2} \right)\,,
\label{eq:masterIntegral}
\end{align}
to perform the integration over the null variable $\xi$. This formula, when expanded in a Taylor series in $\eta$, generates the allowed forms of the spacetime dependence of the tail. The remaining integral over $\eta$ then just supplements these forms with overall multiplicative factors. Depending on the order of the perturbative expansion, some of these factors can be zero, as we will see below for the second-order tails. Because of the factor $(n-2)^{\underline{\ell}}$ in Eq.~(\ref{eq:masterIntegral}), we get nonvanishing results only for $n \geq\ell+2$, which sets a bound on the decay of any nonlinear tail on MS: any nonlinear $\ell$-multipole component of the master scalar decays at least as fast as
\begin{equation}
\frac {r^{\ell+1}} {(t^2 - r^2)^{\ell+1}} \sim \frac {(\vb-\ub)^{\ell+1}} {(\vb\,\ub)^{\ell+1}}
\label{eq:slow_tail}
\end{equation}
from which the decays $r^{\ell+1}/t^{2\ell+2}$ and $1/\ub^{\ell+1}$ at timelike and null infinity, respectively, can be easily read off (the linear Price tail is given by the product of the decay (\ref{eq:slow_tail}) and the factor $t/(t^2 - r^2)$).

\subsection{Vanishing of the second-order gravitational tails and general formulae at higher orders}
\label{subsec:noSecondOrderTails}
To illustrate how the tools of Sec.~\ref{subsec:tailTools} work in practice, we apply them to argue that the second-order tail of a quadrupole gravitational wave is absent. In particular, we consider initial data such that at linear order only $\Phionetwo$ is excited (with some arbitrary seed profile $f_2$; cf. Eq.~(\ref{eq:Phi1})) and the linear gauge vector components are chosen such that the linearized forms of the line elements (\ref{eq:LineElement}) and (\ref{eq:pertExpansion}) match (see Sec.~\ref{sec:BrillTails}). Then, at second order, we get nonvanishing scalar sources $\Stwo_2$ and $\Stwo_4$ (cf. Eqs.~(\ref{eq:scalarSource}) and (\ref{eq:Sources})).

The relevant contribution to the scalar source $\Stwo_2$, responsible for the $\ell=2$ tail, reads
\begin{align}
\Stwo_2 &= \dots + \frac{9}{14 r^4} \left(105 f'_2(\ub) f''_2(\ub) + 23  f_2(\ub) f'''_2(\ub) \right.
\nonumber\\
&
+ \left. 4 f_2^{(-1)}(\ub) f_2^{(4)}(\ub) \right) + \frac{3}{14 r^5} \left(353 \left(f'_2(\ub)\right)^2 \right.
\nonumber\\
&
+ \left. 313  f_2(\ub) f''_2(\ub) + 44 f_2^{(-1)}(\ub) f_2^{(3)}(\ub) \right)
\nonumber\\
& + \frac{6}{7 r^6}  \left(218 f_2(\ub) f'_2(\ub) + 59 f_2^{(-1)}(\ub) f_2''(\ub) \right)
\nonumber\\
& + \frac{108}{7 r^7} \left(12 \left(f_2(\ub)\right)^2 + 13 f_2^{(-1)}(\ub) f_2'(\ub) \right)
\nonumber\\
& + \frac{450}{r^8} \left( f_2^{(-1)}(\ub) f_2(\ub) \right) + \frac{225}{r^9} \left( f_2^{(-1)}(\ub) \right)^2
\label{eq:Stwotwo}
\end{align}
(the terms decaying as $1/r^3$ or slower do not contribute to the tail; see the discussion below Eq.~(\ref{eq:masterIntegral}); the terms decaying as $1/r^5$ or faster contribute to subleading terms of the tail and become important if the preceding leading-order terms vanish; see below). $f_2^{(-1)}(z)=\int_{-\infty}^z f_2(y)\,dy$ is $f_2$ primitive that we assume to be of compact support, i.e. $\int_{-\infty}^{+\infty} f_2(y)\,dy=0$.\footnote{For $\int f_2\,dz\neq0$, regularity at the center fixes the primitive entering the outgoing band to $f_2^{(-1)}(z)=-\int_z^{\infty}f_2(y)\,dy$. It vanishes behind the wave packet but not ahead of it, reflecting a static, pure-gauge deformation of the maximal slices outside the packet (cf.\ Eq.~(55) of Ref.~\cite{Rostworowski:2025hvj}). The only noncompact terms in Eqs.~(\ref{eq:Stwotwo}), (\ref{eq:Stwofour}), (\ref{eq:F2}), and (\ref{eq:F4}) are then those quadratic in $f_2^{(-1)}$. They are static, vanish in the tail region, and can give at most a tail mimicker (cf.\ Sec.~\ref{subsec:tailMimicker}) decaying as $r^3/t^{10}$ at fixed $r$.} We plug Eq.~(\ref{eq:Stwotwo}) into Eq.~(\ref{eq:NLtail}), use Eq.~(\ref{eq:masterIntegral}), and are thus left with a single integral over $\eta$ in Eq.~(\ref{eq:NLtail}). For the leading-order term $\left[ 1/r^4\right]$ in Eq.~(\ref{eq:Stwotwo}) and the leading-order, $\mathcal{O}\left( \eta^0 \right)$, contribution from Eq.~(\ref{eq:masterIntegral}) (with $\ell=2$ and $n=4$), we get zero because the integrand is a total derivative of a compactly supported function. Thus, the leading-order tail $ \sim (\vb-\ub)^3 / (\vb\,\ub)^3$ is ruled out at the second order. The subleading tail gets two contributions: (1) from the leading-order $\left[ 1/r^4\right]$ term in Eq.~(\ref{eq:Stwotwo}) and the subleading, $\mathcal{O}\left( \eta^1 \right)$, contribution from Eq.~(\ref{eq:masterIntegral}) with $\ell=2$ and $n=4$, and (2) from the subleading $\left[ 1/r^5\right]$ term in Eq.~(\ref{eq:Stwotwo}) and the leading-order, $\mathcal{O}\left( \eta^0 \right)$, contribution from Eq.~(\ref{eq:masterIntegral}) with $\ell=2$ and $n=5$. These contributions read
\begin{equation}
\label{eq:subleadingTail}
\mp \frac{36}{5} \frac {(\vb-\ub)^3(\vb+\ub)} {(\vb\,\ub)^4} \int \limits_{-\infty}^{\infty} \left(f'_2(\eta)\right)^2 \, d\eta \,,
\end{equation}
respectively, and thus they cancel exactly. Also the coefficients of the next four subleading candidates for the second-order $\ell=2$ tail, namely
\begin{align}
\frac{ (\vb-\ub)^3\left(2\ub^2 +3\ub\vb +2\vb^2 \right) }{ (\vb\,\ub)^5} \, ,
\nonumber\\
\frac{ (\vb-\ub)^3 (\vb+\ub) \left(5\ub^2 +4\ub\vb +5\vb^2 \right) }{  (\vb\,\ub)^6} \, ,
\nonumber\\
\frac{ (\vb-\ub)^3\left(5\ub^4 + 10\ub^3\vb + 12 \ub^2 \vb^2 + 10 \ub \vb^3 + 5\vb^4 \right) }{ (\vb\,\ub)^7} \, ,
\nonumber\\
\frac{ (\vb-\ub)^3(\vb + \ub)\left(7\ub^4 + 8\ub^3\vb + 12 \ub^2 \vb^2 + 8 \ub \vb^3 + 7\vb^4 \right) }{ (\vb\,\ub)^8} \,
\nonumber
\end{align}
vanish, as we have checked explicitly and as follows in general from Eq.~(\ref{eq:SisLF}) below.

The relevant contribution to the scalar source $\Stwo_4$, responsible for the $\ell=4$ tail, reads
\begin{align}
\Stwo_4 &= \dots + \frac{9}{35 r^6} \left(13 f_2(\ub) f'_2(\ub) - 3  f_2^{(-1)}(\ub) f_2''(\ub) \right)
\nonumber\\
& + \frac{9}{35 r^7} \left(50 \left(f_2(\ub)\right)^2 + 39 f_2^{(-1)}(\ub) f_2'(\ub) \right)
\nonumber\\
& + \frac{162}{5 r^8} \left( f_2^{(-1)}(\ub) f_2(\ub) \right) + \frac{81}{5 r^9} \left( f_2^{(-1)}(\ub) \right)^2 \, .
\label{eq:Stwofour}
\end{align}
Similarly to the $\ell=2$ case, we get a cancellation of the leading and subleading contributions to the $\ell=4$ gravitational tail at second order of the perturbative expansion on MS.

These cancellations are not accidental, and they persist to all orders in the expansion of the Eq. (\ref{eq:masterIntegral}) in $\eta$. To see this, consider a source of the form $\mathcal{L}_\ell[F]$, where $\mathcal{L}_\ell := \pdtt - \pdrr + \ell(\ell+1)/r^2$ is the operator of Eq.~(\ref{eq:masterEq}) and $F = F_k(\ub)/r^k$, with $F_k$ compactly supported. Then
\begin{align}
\mathcal{L}_\ell \left[ \frac{F_k(\ub)}{r^k} \right] ={}& - \frac{2k\, F'_k(\ub)}{r^{k+1}}
\nonumber\\
& + \frac{\left[\ell(\ell+1) - k(k+1)\right] F_k(\ub)}{r^{k+2}} \,,
\label{eq:LofF}
\end{align}
and, when the right-hand side is inserted into Eqs.~(\ref{eq:NLtail}) and (\ref{eq:masterIntegral}), the contributions of its two terms cancel for every spacetime form of the tail. Indeed, denote by $M_n(T,r)$ the right-hand side of Eq.~(\ref{eq:masterIntegral}), with $T=t-\eta$. After an integration by parts in $\eta$ (with no boundary terms, since $F_k$ is compactly supported), the sum of the two contributions becomes
\begin{equation*}
2^k \!\! \int \!\! d\eta \, F_k(\eta) \Bigl[ -k\, \partial_T M_{k+1} + \bigl(\ell(\ell+1)-k(k+1)\bigr) M_{k+2} \Bigr] ,
\end{equation*}
with the bracket evaluated at $T=t-\eta$, and the bracket vanishes identically for $T>r$:
\begin{equation}
k\, \partial_T M_{k+1} = \left[\ell(\ell+1)-k(k+1)\right] M_{k+2} \,.
\label{eq:Mcontiguous}
\end{equation}
We prove Eq.~(\ref{eq:Mcontiguous}) in Appendix~\ref{app:Mcontiguous}. Through Eq.~(\ref{eq:masterIntegral}), it reduces to a standard contiguous relation for the hypergeometric function~\cite{NIST:DLMF}. It also follows directly from the integral on the left-hand side of Eq.~(\ref{eq:masterIntegral}), with the help of the Legendre equation. Heuristically, Eq.~(\ref{eq:Mcontiguous}) reflects the fact that $F$, which is localized near the light cone and vanishes in the tail region, solves $\mathcal{L}_\ell[\Phi] = \mathcal{L}_\ell[F]$. Remarkably, the second-order sources are precisely of this form. For a quadrupole seed with an arbitrary profile $f_2$ with $\int f_2\, dz = 0$ (so that its primitive $f_2^{(-1)}(z)=\int_{-\infty}^z f_2(y)\,dy$ is compactly supported together with $f_2$; this is automatic for odd seeds), we find
\begin{align}
\Stwo_2 &= \frac{s_2(\ub)}{r^2} + \frac{s_3(\ub)}{r^3} + \mathcal{L}_2 \left[ F^{(2)} \right] \,,
\nonumber\\
\Stwo_4 &= \sum_{n=2}^{5} \frac{\tilde{s}_n(\ub)}{r^n} + \mathcal{L}_4 \left[ F^{(4)} \right] \,,
\label{eq:SisLF}
\end{align}
with (we drop the subscript $2$ of $f_2$ and the argument $\ub$)
\begin{align}
F^{(2)} ={}& - \frac{3 \left( 43 f'^2 + 19 f f'' + 4 f^{(-1)} f''' \right)}{28\, r^3}
\nonumber\\
& - \frac{6 \left( 7 f f' + f^{(-1)} f'' \right)}{7\, r^4} - \frac{9 \left( 5 f^2 + 6 f^{(-1)} f' \right)}{14\, r^5}
\nonumber\\
& - \frac{9 f f^{(-1)}}{r^6} - \frac{9 \left( f^{(-1)} \right)^2}{2\, r^7} \,,
\label{eq:F2}
\\
F^{(4)} ={}& - \frac{9 \left( 8 f^2 - 3 f^{(-1)} f' \right)}{350\, r^5} - \frac{9 f f^{(-1)}}{10\, r^6}
\nonumber\\
& - \frac{9 \left( f^{(-1)} \right)^2}{20\, r^7} \,.
\label{eq:F4}
\end{align}
(The coefficients $F_k$ follow from matching Eq.~(\ref{eq:LofF}) to the source from the highest power of $1/r$ down; at $n=\ell+2$ the coefficient $\ell(\ell+1)-k(k+1)$ of $F_\ell$ vanishes and one consistency condition remains, which is satisfied identically.) The remaining terms in Eq.~(\ref{eq:SisLF}) decay as $1/r^{\ell+1}$ or slower and thus do not contribute to the tail. Hence, for a quadrupole ($\ell=2$) seed, \emph{there are no second-order gravitational tails} on MS for $\ell=2$ and $\ell=4$ multipoles, to all orders in the expansion in the spacetime forms (\ref{eq:slow_tail}), (\ref{eq:subleadingTail}), \dots, and for an arbitrary profile $f_2$. We have verified the same structure for an $\ell=4$ seed and for a mixed ($\ell=2)+(\ell=4)$ seed (with $\int f_4\, dz=0$), for all multipoles $\ell=2,\dots,8$ generated at second order (see Appendix~\ref{app:l4seed} for the $\ell=4$ seed), so that there are no second-order tails for these seeds either. We expect the structure (\ref{eq:SisLF}) to hold for seeds of arbitrary multipole content.

This example also shows that predictions of nonlinear tails based only on the leading terms of the source near the light cone should be taken with caution \cite{Ling:2025wfv, Kehagias:2025xzm}: at second order on MS, the leading contribution (if nonzero) and all the subleading ones cancel exactly.

Although we have carried out the calculation explicitly only at second order, its structure carries over to any order of the perturbative expansion. At each order, under the same assumption as in Eq.~(\ref{eq:NLtail}), the scalar source $\Sil$ can be expanded in inverse powers of $r$, and the master integral (\ref{eq:masterIntegral}) then implies that the tails at any order are combinations of the spacetime forms (\ref{eq:slow_tail}), (\ref{eq:subleadingTail}), and those listed below Eq.~(\ref{eq:subleadingTail}) (shown there for $\ell=2$; analogous forms follow for other multipoles), with multiplicative factors given by integrals over $\eta$ of the coefficients of the source. Which of these factors vanish depends on the order of the perturbative expansion, as we have seen above at second order.

\subsection{Tail mimickers from noncompact initial data}
\label{subsec:tailMimicker}
We wish to stress that proper control of the initial data is crucial for a correct identification of gravitational tails. Taking the quadrupole ($\ell=2$) as an illustrative example, suppose that $\left. \dotPhionetwo\right|_{t=0} =0$ and
\begin{equation}
\left. \Phionetwo\right|_{t=0} =:\phi(r) = a_2/r^2+ a_3/r^3+ a_4/r^4 + \mathcal{O}\left( 1/r^5\right)
\label{eq:Phit0decay}
\end{equation}
is of noncompact support. Such initial data are generated by an odd seed function $f_2$ in Eq.~(\ref{eq:Phi1}) that satisfies
\[
-2 f''_2 + 6 f'_2/r -6f_2/r^2 = \phi
\]
with the solution
\[
f_2(r) = \frac14 \left(r \int^r \phi(\tilde{r}) \,d\tilde{r} - r^3 \int^r \frac{\phi(\tilde{r})}{\tilde{r}^2} \,d\tilde{r} \right) \, .
\]
Thus, asymptotically, the seed function behaves as $f_2 = -a_2/6 - a_3/(16r)- a_4/\left(30r^2\right) + \mathcal{O}\left( 1/r^3\right)$. Interestingly, the free wave evolution (according to the homogeneous part of Eq.~(\ref{eq:masterEq})) of the initial data generated by such a seed function gives, in the spacetime region $\ub,\vb \gg 0$,
\begin{equation}
\Phionetwo =-\frac {a_3(\vb-\ub)^3} {8(\vb\,\ub)^3}-\frac {a_4(\vb-\ub)^3(\vb+\ub)} {5(\vb\,\ub)^4} + \dots
\label{eq:init_data_tail} \,,
\end{equation}
with a spacetime dependence that is exactly the same as that of the tails (see the discussion below Eq.~(\ref{eq:masterIntegral})). Of course, exactly the same effect is present for any nonlinear contribution to the master scalar, $\Phiil$, with $1<i$. Thus, to extract the nonlinear gravitational tails, we have to eliminate noncompact initial data for $\Phiil$ and $\dotPhiil$ on the initial slice.

Similarly, suppose that, again for the quadrupole ($\ell=2$), we have $\left. \Phionetwo\right|_{t=0} =0$ and
\begin{equation}
\left. \dotPhionetwo\right|_{t=0} =:\psi(r) = a_2/r^2+ a_3/r^3+ a_4/r^4 + \mathcal{O}\left( 1/r^5\right)
\label{eq:dotPhit0decay}
\end{equation}
is of noncompact support. Such initial data are generated by an even seed function $f_2$ in Eq.~(\ref{eq:Phi1}) that satisfies
\[
-2 f'''_2 + 6 f''_2/r -6f'_2/r^2 = \psi \, .
\]
Thus
\[
f'_2(r) = \frac14 \left(r \int^r \psi(\tilde{r}) \,d\tilde{r} - r^3 \int^r \frac{\psi(\tilde{r})}{\tilde{r}^2} \,d\tilde{r} \right) \,
\]
and, asymptotically, the seed function behaves as $f_2 = -a_2 r/6 - a_3 \ln(r)/16 + a_4/\left(30r\right) + \mathcal{O}\left( 1/r^2\right)$. Now, the free wave evolution (according to the homogeneous part of Eq.~(\ref{eq:masterEq})) of the initial data generated by such a seed function gives, in the spacetime region $\ub,\vb \gg 0$,
\begin{align}
\Phionetwo &= a_3 \left( \frac{(\vb+\ub)(\vb^2 - 8\vb\ub + \ub^2)}{16 \vb^2 (\vb-\ub) \ub^2} + \frac34 \frac{\ln(\vb/\ub)}{(\vb-\ub)^2} \right)
\nonumber\\
&+ \frac {a_4(\vb-\ub)^3} {15(\vb\,\ub)^3} + \dots
\label{eq:dotinit_data_tail} \,,
\end{align}
with subleading logarithmic terms present. The corresponding decays, $a_3 r^3 / (5 t^5) + \mathcal{O}\left( 1/t^6\right)$ and $a_3 / (16 \ub^2) + \mathcal{O}\left( 1/\ub^3\right)$ at timelike and null infinity, respectively, can be easily extracted. We have verified Eq.~(\ref{eq:dotinit_data_tail}) by direct numerical integration of the free master equation. This case does not arise for the time-symmetric initial data considered in Sec.~\ref{sec:BrillTails}. These decays are two powers slower than the linear Price tails. At null infinity, they coincide with the rate ($u^{-4}$ for $\Psi_4$) of the quasinormal-mode-driven second-order tail considered in Ref.~\cite{Ma:2024hzq} as a possible origin of the slow decays observed there. Noncompact, non-time-symmetric initial data thus provide yet another, purely linear, mechanism with the same rate.

\section{Example: Nonlinear tails for $\ell=2$ Brill initial data}
\label{sec:BrillTails}
In order to use the perturbative expansion discussed in Sec.~\ref{sec:pert} to generate the line element (\ref{eq:LineElement}) perturbatively, and in particular to generate suitable third-order precise initial data, we need to adjust the gauge vector components in Eqs.~(\ref{eq:htt})--(\ref{eq:h-}) to comply with the form of the line element (\ref{eq:LineElement}), the regularity conditions for the metric functions, the maximal slicing condition, and the gauge choice for the lapse function. We show how this is achieved for the quadrupole seed.

\subsection{Linear order and the gauge}
\label{subsec:linearGauge}
We expand the metric functions in Eq.~(\ref{eq:LineElement}) perturbatively:
\begin{align}
\eta &= \qone_1\, \epsilon  + \qtwo_1 \, \epsilon^2  + \qthree_1 \, \epsilon^3  + \mathcal{O}\left( \epsilon^4 \right) \,,
\label{eq:etaPert}
\\
\phi &=  1 +\qone_2\, \epsilon  + \qtwo_2 \, \epsilon^2  + \qthree_2 \, \epsilon^3  + \mathcal{O}\left( \epsilon^4 \right) \,,
\label{eq:phiPert}
\\
\alpha &=  1 +\qone_3\, \epsilon  + \qtwo_3 \, \epsilon^2  + \qthree_3 \, \epsilon^3  + \mathcal{O}\left( \epsilon^4 \right) \,,  \quad
\\
\br &= \qone_4\, \epsilon  + \qtwo_4 \, \epsilon^2  + \qthree_4 \, \epsilon^3  + \mathcal{O}\left( \epsilon^4 \right) \,,
\\
\bu &= \qone_5\, \epsilon  + \qtwo_5 \, \epsilon^2  + \qthree_5 \, \epsilon^3  + \mathcal{O}\left( \epsilon^4 \right) \,
\end{align}
and then equate the metric obtained from the line element (\ref{eq:LineElement}) with the perturbative expansion (\ref{eq:pertExpansion})--(\ref{eq:polarT-}), order by order. At linear order in $\epsilon$ we wish to excite only quadrupolar waves; thus, we truncate the multipole expansion in Eqs.~(\ref{eq:polarT_ab})--(\ref{eq:polarT-}) at $\ell=2$ (it is necessary to include also the $\ell=0$ gauge degrees of freedom in the sums). Thus, we get\footnote{First, from the $tt$, $tr$, $tu$, $uu$, and $\varphi\varphi$ components of the metric we get Eqs.~(\ref{eq:q11})--(\ref{eq:q15}), and then, from the $rr$ component, we get Eqs.~(\ref{eq:hl2rr}) and (\ref{eq:hl0rr}).}
\begin{align}
\qone_1 &= \frac{3}{r^2} \left( 1- u^2 \right) \honetwo_{-} = \frac{3}{r^2} \left( 1- u^2 \right) \xionetwo_u \,,
\label{eq:q11}
\\
\qone_2 &= \frac{1}{8 r^2} \left[ \left( 3u^2 -1 \right) \honetwo_{+} + 2 \left( 1- u^2 \right) \honetwo_{-} \right.
\nonumber\\
& + \left. 2 \honezero_{+} \right]  = \frac{\xionezero_r}{2 r} + \frac{1 - 2 u^2}{2 r^2} \xionetwo_u
\nonumber\\
& + \frac{1 - 3 u^2}{8 r} \left( 2 \pdr \xionetwo_u - r \pdr \Phionetwo - 3 \Phionetwo \right)\,,
\label{eq:q12}
\\
\qone_3 &= \frac{1}{4} \left[ \left( 1 - 3u^2 \right) \honetwo_{tt} - 2 \honezero_{tt} \right] \,,
\label{eq:q13}
\\
\qone_4 &= -\frac{1}{2} \left( 1 - 3u^2 \right) \honetwo_{tr} + \honezero_{tr}\,,
\label{eq:q14}
\\
\qone_5 &= \frac{3}{r^2} u  \left( 1- u^2 \right) \honetwo_{tu}
\label{eq:q15}
\end{align}
and
\begin{align}
\label{eq:hl2rr}
\honetwo_{rr} &= \frac1{r^2} \left( \honetwo_{+} - 2 \honetwo_{-} \right) \,,
\\
\label{eq:hl0rr}
\honezero_{rr} &= \frac1{r^2} \left( \honezero_{+} + 2 \honetwo_{-} \right) \,,
\end{align}
which, using Eqs.~(\ref{eq:htt})--(\ref{eq:h-}), translate into (cf. Eq.~(\ref{eq:xilrGaugeCondition})):
\begin{align}
\label{eq:xionetwou}
2r \pdrr \xionetwo_u - 6 \pdr \xionetwo_u &= r^2 \pdrr \Phionetwo - 6 \Phionetwo \,,
\\
r ^2 \pdr \xionezero_r  - r \xionezero_r&= \xionetwo_u \,.
\label{eq:xionezeror}
\end{align}
Integration of these equations yields\footnote{After putting Eq.~(\ref{eq:xionetwou}) into the form
\[
\pdr \left( \frac1{r^3} \pdr \xionetwo_u \right) = \pdr \left( \frac{\pdr \Phionetwo}{2r^2} + \frac{\Phionetwo}{r^3} \right) \,,
\]
which is suitable for taking its first radial integral, we use the explicit form of $\Phionetwo$:
\[
\Phionetwo = f''_2(\ub) + g''_2(\vb) + 3 \frac{ f'_2(\ub) - g'_2(\vb)}{r}+ 3 \frac{ f_2(\ub) + g_2(\vb)}{r^2} \, ,
\]
cf. Eq.~(\ref{eq:Phi1}).}
\begin{align}
\xionetwo_u  &= \frac12 \left( r f_2''(\ub) + r g_2''(\vb) + 2 f_2'(\ub) - 2 g_2'(\vb) \right)
\nonumber\\
& +\cltwo_u (t)
\label{eq:xionetwouSol}
\\
\xionezero_r  &= -\frac1{2r} \left( f_2'(\ub) - g_2'(\vb) + \cltwo_u (t) \right)
\,,
\end{align}
where we have set two of the three integration constants to zero to ensure the correct asymptotic behavior (otherwise $h_{\mu\nu}$ would not be explicitly asymptotically flat). The regularity condition at the center for the metric function $\eta$ (taking into account the condition $g_2=-f_2$) requires
\begin{equation}
\label{eq:gaugeRegularity}
\cltwo_u(t) = - 2 f_2'(t)
\end{equation}
and is responsible for the slow $\mathcal{O}\left(1/r^2\right)$ decay of $\eta$ as $r\rightarrow \infty$, within some time window, even for a compactly supported seed function $f_2$. The gauge vector components $\xionetwo_t$ and $\xionezero_t$, entering Eqs.~(\ref{eq:q13})--(\ref{eq:q15}), are then set by the maximal slicing condition \cite{Rostworowski:2025hvj}.

\begin{figure*}[tp]
\centering
\begin{tabular}{cc}
\includegraphics[width=0.46\textwidth]{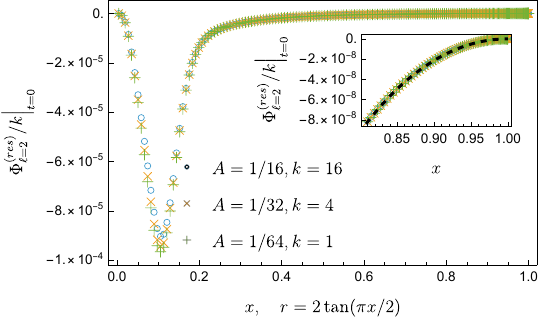} &
\includegraphics[width=0.46\textwidth]{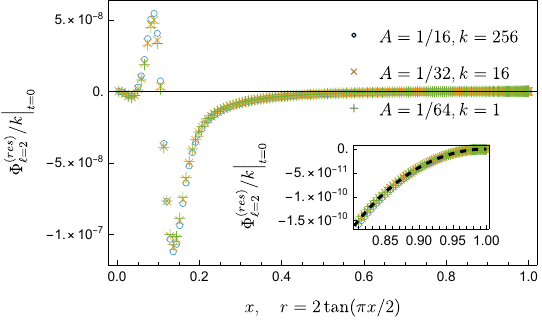}
\\[1mm]
\includegraphics[width=0.46\textwidth]{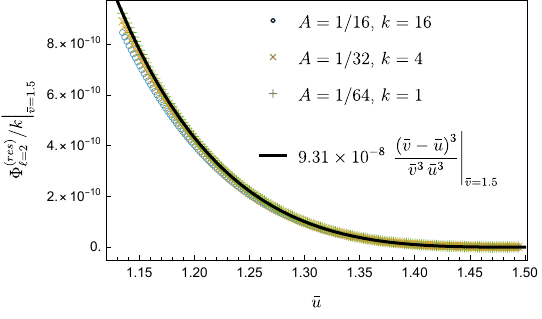} &
\includegraphics[width=0.46\textwidth]{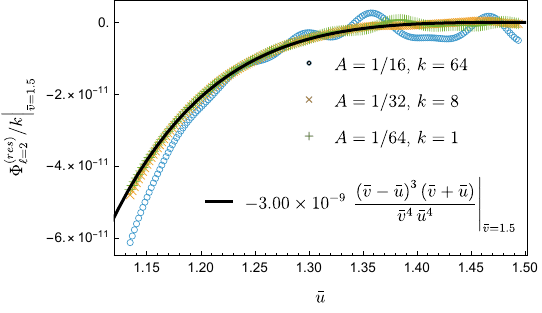}
\\[1mm]
\includegraphics[width=0.46\textwidth]{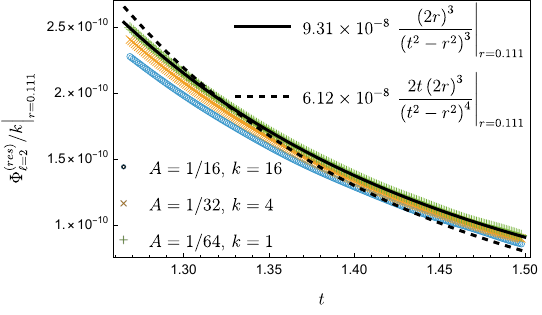} &
\includegraphics[width=0.46\textwidth]{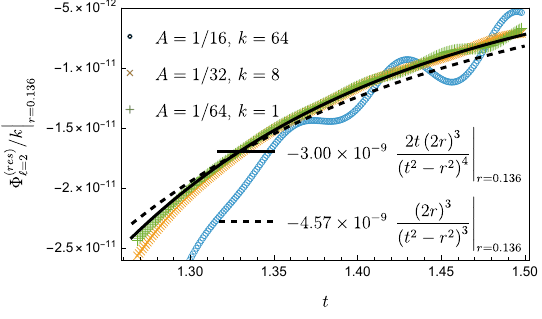}
\end{tabular}
\caption{$\Philtwores$, as defined in Eq.~(\ref{eq:Philres}), for the initial data generated by $\epsilon \Phionetwo$ with $f_2(z)=\sigma^4\, \frac{d}{dz}\exp\left[ - \left(z/\sigma\right)^2\right]$, $\epsilon= (8/\pi)^{1/4}\,A /\sqrt{63}$, and $\sigma=1/4$, for the first-order precise (left column) and third-order precise (right column) initial data: on the initial slice (top row), along $\ub$ for fixed $\vb=1.5$ (middle row), and along $t$ for fixed small $r$ (bottom row); the middle and bottom rows serve as proxies for the behavior at null and timelike infinity, respectively (the fitted formulae are exact spacetime functions, valid wherever $\ub,\vb \gg \sigma$, so access to null infinity is not needed). Each plot shows $\Philtwores$ for three initial amplitudes differing by factors of $2$, namely $A=1/64, \, 1/32, \, 1/16$, rescaled by an integer $k$. The scaling with $k$ within each plot, with the appropriate powers $2^m$, clearly shows the order of the effect ($m=2$ for the left column; $m=4$ for the right column, top row; and $m=3$ for the right column, middle and bottom rows). All fits are made for the smallest-amplitude data ($A=1/64$). One-parameter fits for the decays along $\ub$ for fixed $\vb$ (middle row) are included; the same formulae, without refitting, are plotted along $t$ for fixed $r$ (bottom row). For the third-order precise data the fit gives $-3.00\times10^{-9}(\vb-\ub)^3(\vb+\ub)/(\vb\,\ub)^4$, an effective amplitude; see Sec.~\ref{subsec:numerics}. The fits $6.12\times10^{-8} (\vb-\ub)^3(\vb+\ub)/(\vb\,\ub)^4$ and $-4.57\times10^{-9} (\vb-\ub)^3/(\vb\,\ub)^3$, which would hardly be distinguishable from the solid lines in the middle-row plots of the left and right columns, respectively (and are not included in the middle-row plots), are clearly disfavored by the bottom-row plots. The fit of the polynomial decay $\Philtwores |_{t=0} = -3.35\times10^{-6}/r^2 - 7.73\times10^{-7}/r^3+\mathcal{O}(1/r^4)$ (with $r = 2 \tan(\pi x /2)$) at spatial infinity (inset in the top-left plot) explains well the second-order decays observed in the middle and bottom rows of the left column as tail mimickers coming from the noncompact support of $\Philtwores |_{t=0}$; cf. Eqs.~(\ref{eq:Phit0decay}) and (\ref{eq:init_data_tail}). The polynomial decay of $\Philtwores |_{t=0}$ at spatial infinity for the third-order precise initial data (inset in the top-right plot) is an $\epsilon^4$ effect; thus, its $\epsilon^4$ tail mimicker is masked by the genuine nonlinear, third-order gravitational tail (right column, middle and bottom plots). The oscillations for the largest amplitude (blue circles) in the middle and bottom plots of the right column are numerical artifacts due to instabilities of the code for higher multipoles at the center.}
\label{fig:fig1}
\end{figure*}

\subsection{Third-order precise Brill initial data}
\label{subsec:BrillData}
To further simplify the discussion of the initial data, in particular to avoid dealing with the $\xiil_t$ components at higher orders, from now until the end of this section we assume that the seed function $f_2$ is \emph{odd}, we use Eq.~(\ref{eq:etaPert}) to generate an $\epsilon$-dependent family of initial data for $\eta$ at $t=0$, and, consistently, we set $\left. K^i_{\,\,j} \right|_{t=0} = 0$
, i.e., we assume time-symmetric initial data at the moment of time symmetry ($t\rightarrow -t$ is a symmetry of the solution with such initial data).
These are the so-called Brill waves \cite{Brill:1959qfp}. Thus, in what follows, we focus on Eqs.~(\ref{eq:etaPert}) and (\ref{eq:phiPert}), because for Brill waves they are sufficient to construct third-order precise initial data. We stress that if we generate the initial Cauchy data for EE with $\eta / \left( 1-u^2 \right) = 3 \xionetwo_u \, \epsilon/ r^2$, with $\xionetwo_u$ generated by the seed $f_2$ according to Eq.~(\ref{eq:xionetwouSol}), then, once we solve the Hamiltonian constraint for $\phi$ and extract $\Philnum$ with Eq.~(\ref{eq:Philnum}) on the initial slice, we get $\Philres \sim \mathcal{O}\left( \epsilon^2 / r^2\right)$ (due to the nonlinearities in the Hamiltonian constraint and the noncompact support of $\eta$). Such initial data mimic a second-order tail just through their free wave evolution. To eliminate this effect, we need to go to higher orders of the perturbative expansion: repeating steps (\ref{eq:q11})--(\ref{eq:xionezeror}) at second order (truncating the multipole expansion at $\ell=4$) and then at third order (truncating the multipole expansion at $\ell=6$), and assuming $\left. \Phitwol \right|_{t=0}=0=\left. \Phithreel \right|_{t=0}$, we get
\begin{align}
\left. \qtwo_1 \right|_{t=0}  & = \frac{3}{r^2} \left( 1- u^2 \right) \left[ \xitwotwo_u - \frac52 \left( 1 - 7 u^2 \right) \xitwofour_u \right]
\nonumber\\
& \hskip-1cm \left. + \frac13 \qone_1 \left( \qone_1 - 12 \qone_2 \right) \right|_{t=0} \,,
\label{eq:q21}
\end{align}
\begin{align}
\left. \qtwo_2 \right|_{t=0} & =  - \frac19 \left(\qone_1\right)^2 - \frac32 \left(\qone_2\right)^2 + \frac{1 - 2 u^2}{2 r^2} \xitwotwo_u
\nonumber\\
& \hskip-1cm + \frac{\xitwozero_r}{2 r} + \frac{1 - 3 u^2}{8 r} \left( 2 \pdr \xitwotwo_u - r\, \Qtwotwo \right)
\nonumber\\
& \hskip-1cm - \frac{3 - 30 u^2 + 35 u^4}{32 r} \left( 2 \pdr \xitwofour_u - r\, \Qtwofour \right)
\nonumber\\
& \hskip-1cm \left.  - \frac{17 - 160 u^2 + 175 u^4}{8 r^2} \xitwofour_u \right|_{t=0} \,,
\label{eq:q22}
\end{align}
\begin{align}
\left. \qthree_1 \right|_{t=0}  & = \frac{3}{r^2} \left( 1- u^2 \right) \left[ \xithreetwo_u - \frac52 \left( 1 - 7 u^2 \right) \xithreefour_u \right.
\nonumber\\
& \hskip-1cm \left. + \frac{35}{8} \left( 1 - 18 u^2 + 33 u^4 \right) \xithreesix_u \right] - \frac29 \left( \qone_1 \right)^3
\nonumber\\
& \hskip-1cm + \frac43 \qone_2 \left( \qone_1 \right)^2 - 4 \qone_2 \qtwo_1
\nonumber\\
& \hskip-1cm + \left. \qone_1 \left( -6 \left(\qone_1 \right)^2 + \frac23 \qtwo_1 - 4 \qtwo_2 \right) \right|_{t=0} \,,
\label{eq:q31}
\end{align}
with
\begin{align}
\label{eq:xitwofouru}
& \left. \left( r^2 \pdrr - 3 r \pdr - 12 \right)  \xitwofour_u \right|_{t=0}
\nonumber\\
= & \left. \frac{r^2}2 \left( r \pdr - 10 \right)  \Qtwofour \right|_{t=0} \,,
\end{align}
\begin{align}
\label{eq:xitwotwou}
& \left. \left( r^2 \pdrr - 3 r \pdr \right)  \xitwotwo_u \right|_{t=0}
\nonumber\\
= & \left.  \frac{r^2}{2} \left( r \pdr - 3 \right)  \Qtwotwo - 5  \xitwofour_u  \right|_{t=0} \,,
\end{align}
\begin{align}
&\left. \left( r \pdr - 1 \right)  \xitwozero_r \right|_{t=0}
\nonumber\\
= & \left. \frac1r \left(\xitwofour_u + \xitwotwo_u \right) - \frac{r}{2} \hhtwolzero_{rr} \right|_{t=0} \,,
\label{eq:xitwozeror}
\end{align}
and
\begin{align}
\label{eq:xithreesixu}
& \left. \left( r^2 \pdrr - 3 r \pdr - 32 \right)  \xithreesix_u \right|_{t=0}
\nonumber\\
= & \left. \frac{r^2}2 \left( r \pdr - 21 \right)  \Qthreesix \right|_{t=0} \,,
\end{align}
\begin{align}
\label{eq:xithreefouru}
& \left. \left( r^2 \pdrr - 3 r \pdr - 12 \right)  \xithreefour_u \right|_{t=0}
\nonumber\\
= & \left. \frac{r^2}2 \left( r \pdr - 10 \right)  \Qthreefour - 9 \xithreesix_u \right|_{t=0} \,,
\end{align}
\begin{align}
\label{eq:xithreetwou}
& \left. \left( r^2 \pdrr - 3 r \pdr \right)  \xithreetwo_u \right|_{t=0} = \frac{r^2}{2} \left( r \pdr - 3 \right)  \Qthreetwo
\nonumber\\
& \left.  \hskip 2cm - 5 \left( \xithreesix_u + \xithreefour_u \right) \right|_{t=0} \,.
\end{align}
We have not managed to integrate Eqs.~(\ref{eq:xitwofouru})--(\ref{eq:xithreetwou}) in full generality, but they can be easily integrated for the seed function
\begin{equation}
f_2(z)=\sigma^4\, \frac{d}{dz}\exp\left[ - \left(z/\sigma\right)^2\right]
\label{eq:TSseed}
\end{equation}
to produce third-order precise initial data for $\eta$ according to Eq.~(\ref{eq:etaPert}). The details of these calculations are collected in Appendix~\ref{app:3rdOID}.

\subsection{Numerical results}
\label{subsec:numerics}
Our analytical predictions are supported by the results of numerical simulations summarized in Fig.~\ref{fig:fig1}, where we compare the evolution of first-order precise (left column) and third-order precise (right column) initial data generated by the seed (\ref{eq:TSseed}).

All data in Fig.~\ref{fig:fig1} come from the initial data generated by the quadrupole seed (\ref{eq:TSseed}) with $\sigma=1/4$, $\epsilon= (8/\pi)^{1/4}\,A /\sqrt{63}$, and $A=1/16,\,1/32,\,1/64$; the normalization in the $\epsilon=\epsilon(A)$ relation is set to get $M_{lin}/\sigma = A^2$, where $M_{lin}$ is the linearized approximation to the spacetime ADM mass, see Sec.~IIIB of Ref.~\cite{Rostworowski:2025hvj}. All fits in Fig.~\ref{fig:fig1} are made for $A=1/64$.

For the first-order precise data, the residual $\Philtwores$ scales as $\epsilon^2$, both on the initial slice and at late times. This second-order signal is not a genuine tail: it is fully explained as a tail mimicker, i.e., the free evolution of the noncompactly supported residual $\Philtwores |_{t=0} = \mathcal{O}\left( \epsilon^2 / r^2\right)$. Quantitatively, the fitted initial decay $\Philtwores |_{t=0} \approx a_2/r^2 + a_3/r^3$ with $a_3 = -7.73\times10^{-7}$ (inset in the top-left plot) predicts, by Eq.~(\ref{eq:init_data_tail}), the late-time behavior $-\frac{a_3}{8}(\vb-\ub)^3/(\vb\,\ub)^3 = 9.66\times10^{-8}\,(\vb-\ub)^3/(\vb\,\ub)^3$, in good agreement with the amplitude $9.31\times10^{-8}$ fitted to the late-time data (the $a_2$ term does not contribute to the tail).

For the third-order precise data, the initial residual is pushed to $\mathcal{O}\left( \epsilon^4 \right)$, while the late-time signal scales as $\epsilon^3$ for all three amplitudes: this is the genuine nonlinear, third-order gravitational tail, and the $\epsilon^4$ tail mimicker is subdominant. The late-time data are well described by the one-parameter formula $c_1 (\vb-\ub)^3(\vb+\ub)/(\vb\,\ub)^4$ with $c_1 = -3.00\times10^{-9}$ (for $A=1/64$), fitted along $\ub$ at fixed $\vb$ (middle row); the fitted amplitude depends only weakly on the chosen $\vb$, and the same formula, without refitting, describes the decay along $t$ at fixed (small) $r$ (bottom row). The alternative leading form $(\vb-\ub)^3/(\vb\,\ub)^3$, which fits the null data almost equally well, is disfavored at fixed $r$.

We stress, however, that our evolutions end at $t \approx 1.5 \approx 6\sigma$, so that $\ub$ and $\vb$ are only a few times the width $\sigma$ of the seed (although they are very large in units of the ADM mass, $M_{ADM}\approx \sigma A^2$). In this regime the subleading forms of the tail listed below Eq.~(\ref{eq:subleadingTail}) are not negligible: at the third order, the relative size of two consecutive forms is of order $\sigma/\ub$ times numerical factors that are not small. Moreover, on the short available time window, the leading and subleading forms are almost degenerate, and multiparameter fits are not stable. Therefore the fitted $c_1$ should be regarded as an effective amplitude: the present data establish the presence of the third-order tail and are consistent with its leading spacetime form, but they do not allow us to separate the leading-order contribution from the subleading ones. An analytical prediction of the amplitudes of the consecutive forms of the third-order tail, and its comparison with longer numerical evolutions, is left for future work.

\subsection{Numerical code}
\label{subsec:code}
Our numerical results are a byproduct of ongoing efforts to reproduce the numerical results of Ref.~\cite{Abrahams:1993wa} with modern numerical techniques.

The code is spectral in the angular variable $u=\cos\theta$ and pseudospectral single-domain in a compactified radial variable $x$, with $r=L \tan(\pi x/2)$; we usually set the compactification scale $L=2$.  We use the symmetries of the solution, namely instead of a single odd in $r$ function $\hatkru$ we use $\hatkru/r$ thus getting all functions even and represented on Chebyshev nodes with $0<x\leq 1$ and suitable Dirichlet boundary conditions at $x=1$. The number of Chebyshev nodes $n_x$ in the interval $-1 \leq x \leq 1$ is even and typically $300 \leq n_x \leq 500$  (because of the symmetry in $x$ the information is stored only for $n_x/2$ modes). We also use the fact that for seed functions with only even multipoles $\ell$ excited, all functions have a definite parity with respect to the equatorial plane $u=0$ and thus with $n_u$ coefficients we cover $0 \leq \ell \leq 2n_u - 1$ multipoles. The numerical data presented on Fig.~\ref{fig:fig1} were obtained for $n_x/2=201$ and $n_u=16$ and checked against $n_x/2=151$ and $n_u=12$ with a positive outcome.

\section{Conclusions}
\label{sec:conclusions}
We studied the relaxation to MS of small gravitational (vacuum) perturbations, under the simplifying assumptions of axially symmetric, twist-free perturbations within the ansatz (\ref{eq:LineElement}). Our main findings are as follows.

(i) There are no second-order gravitational tails on MS for quadrupole ($\ell=2$) and hexadecapole ($\ell=4$) seeds and for their coupling. For the quadrupole and for the $\ell=4$ multipole generated at second order by a quadrupole seed, the tail-relevant part of the second-order scalar source has the structure $\mathcal{L}_\ell[F]$, Eq.~(\ref{eq:SisLF}), with $F$ local in the seed and localized near the light cone, so that all coefficients of the tail vanish, for an arbitrary seed profile. The same structure holds for an $\ell=4$ seed and for a mixed $(\ell=2)+(\ell=4)$ seed, for all multipoles $\ell=2,\dots,8$ generated at second order. In particular, the leading and the subleading contributions cancel exactly, which shows that predictions of nonlinear tails based only on the leading terms of the source near the light cone should be taken with caution. A general proof for seeds of arbitrary multipole content, for example through a quadratic field redefinition that makes the structure $\Stwol=\mathcal{L}_\ell[F]$ manifest, is left for future work.

(ii) The third-order gravitational tail is present. With initial data that are third-order precise with respect to the perturbative expansion, the residual on the initial slice is pushed to $\mathcal{O}(\epsilon^4)$, while the late-time signal scales as $\epsilon^3$; for first-order precise data, the late-time signal is instead dominated by a second-order tail mimicker coming from the noncompact support of the initial residual. Thus, proper control over the initial data is indispensable for identifying nonlinear tails.

(iii) For the time-symmetric (Brill-type) initial data considered here, the third-order tail is well described by the one-parameter formula $(\vb-\ub)^{\ell+1}(\vb+\ub)/(\vb\,\ub)^{\ell+2}$, both along $\ub$ at fixed $\vb$ and along $t$ at fixed $r$. The decay rates of this leading form coincide with those predicted by Price \cite{Price:1971fb} for linear gravitational tails on the Schwarzschild background, namely $1/t^{2\ell+3}$ and $1/\ub^{\ell+2}$ at timelike and null infinity, respectively. However, our evolutions are too short to separate this leading form from the subleading ones, so the fitted amplitude should be regarded as effective.

Since our Cauchy-type simulations do not give direct access to null infinity, it is crucial in our case to use the full spacetime dependence of the tail and not just its asymptotic forms. It would be very interesting to check our predictions with a hyperboloidal formulation \cite{Zenginoglu:2007jw, Zenginoglu:2009ey, Bizon:2008zd, Zenginoglu:2024bzs}, which would give direct access to null infinity and to much later times. A quantitative prediction of the amplitudes of the consecutive forms of the third-order tail is possible along the lines of Sec.~\ref{sec:tails}, and we will report on it, together with longer numerical evolutions, in future work. It would also be interesting to study other (generic) families of initial data to check whether the slower decay of the form $(\vb-\ub)^{\ell+1}/(\vb\,\ub)^{\ell+1}$ can be induced.

Tails are far-field effects; therefore, we expect our findings on nonlinear tails for the relaxation to MS to carry over, at least qualitatively, to the relaxation to the Schwarzschild BH, including the cancellations at second order: we expect any second-order tail to be a curvature-induced effect, with an amplitude of first order in the mass, $\mathcal{O}(\epsilon^2 M)$, i.e., vanishing in the flat-space limit. We also expect formulae of type
\begin{equation}
\frac {(\vb-\ub)^{\ell+1}} {(\vb\,\ub)^{\ell+1}}, \qquad \frac {(\vb-\ub)^{\ell+1}(\vb+\ub)} {(\vb\,\ub)^{\ell+2}}, \qquad \dots \, ,
\end{equation}
following from the master formula (\ref{eq:masterIntegral}), to be useful to fit the Schwarzschild tails, in particular for simulations that are not done with hyperboloidal slicing and thus do not have direct access to null infinity. We hope that this paper will spark more systematic investigation of nonlinear gravitational tails.

\section*{Acknowledgments}
The author wishes to thank Oleg Evnin for stimulating discussions that were crucial for properly identifying the second-order effects seen in the left column of Fig.~\ref{fig:fig1} as tail mimickers coming from the noncompact support of first-order precise initial data. Claude (an AI model developed by Anthropic) found that the tail-relevant part of the second-order sources has the form $\mathcal{L}_\ell[F]$, Eq.~(\ref{eq:SisLF}), which turned the evidence for the vanishing of the second-order gravitational tails, presented at the beginning of Sec.~\ref{subsec:noSecondOrderTails}, into the proof given at its end. The proofs of the identity (\ref{eq:Mcontiguous}) given in Appendix~\ref{app:Mcontiguous} emerged from a detailed discussion between the author and Claude, prompted by the author's critical reading of an earlier, heuristic version of the argument. Claude was also used for independent symbolic and numerical checks of the formulae (in particular, of the tail mimickers in Sec.~\ref{subsec:tailMimicker} and of the fits in Fig.~\ref{fig:fig1}), and for editing and revising the text. The author takes full responsibility for the content of the article and for any remaining mistakes.

This work was supported by the National Science Centre Grant No. 2017/26/A/ST2/00530.

\appendix

\section{Proof of Eq.~(\ref{eq:Mcontiguous})}
\label{app:Mcontiguous}
In this Appendix we prove the identity (\ref{eq:Mcontiguous}) for $T>r>0$, for all $\ell\geq 0$ and all integers $k\geq 1$. Here
\begin{equation}
M_n(T,r)=\int\limits_{T-r}^{T+r}\frac{P_\ell(\mu)}{x^n}\,dx\,,\qquad
\mu=\frac{r^2-T^2}{r\,x}+\frac{T}{r}\,,
\label{eq:appMdef}
\end{equation}
is the left-hand side of Eq.~(\ref{eq:masterIntegral}), written in terms of $x=\xi-\eta$ and $T=t-\eta$. We give two proofs. The first one uses the closed form (\ref{eq:masterIntegral}) and a standard contiguous relation for the hypergeometric function. The second one works directly with the integral (\ref{eq:appMdef}) and uses only the Legendre equation.

\textit{Proof 1 (hypergeometric).} Let $z=r^2/T^2\in(0,1)$, $c=\ell+3/2$, $a_n=(\ell+2-n)/2$, $b_n=(\ell+3-n)/2$, and $h_n(z)={}_2F_1(a_n,b_n;c;z)$ be the hypergeometric function in Eq.~(\ref{eq:masterIntegral}). Since $T^{n-\ell-2}(T^2-r^2)^{1-n}=T^{-(n+\ell)}(1-z)^{1-n}$, Eq.~(\ref{eq:masterIntegral}) reads
\begin{equation}
M_n=q_\ell\,(n-2)^{\underline{\ell}}\;r^{\ell+1}\,T^{-(n+\ell)}(1-z)^{1-n}\,h_n(z)\,,
\label{eq:appMz}
\end{equation}
with $q_\ell=(-1)^\ell\,2/(2\ell+1)!!$. For $k\leq\ell$ both sides of Eq.~(\ref{eq:Mcontiguous}) vanish: $(k-1)^{\underline{\ell}}=0$, and either $k^{\underline{\ell}}=0$ (for $k<\ell$) or $\ell(\ell+1)-k(k+1)=0$ (for $k=\ell$). Let $k\geq\ell+1$. On functions of $z$, $T\partial_T=-2z\,\partial_z$, and $\partial_T$ acts on the three factors $T^{-(k+1+\ell)}$, $(1-z)^{-k}$, and $h_{k+1}(z)$ in Eq.~(\ref{eq:appMz}) with $n=k+1$. This gives
\begin{align}
\partial_T M_{k+1} ={}& -\frac{2\,q_\ell\,(k-1)^{\underline{\ell}}\;r^{\ell+1}}{T^{k+\ell+2}(1-z)^{k+1}}
\Bigl[ z(1-z)\,h_{k+1}'
\nonumber\\
&+ \Bigl(\frac{k+\ell+1}{2}+\frac{k-\ell-1}{2}\,z\Bigr) h_{k+1} \Bigr] .
\end{align}
We use $k^{\underline{\ell}}=k\,(k-1)^{\underline{\ell}}/(k-\ell)$ and $\ell(\ell+1)-k(k+1)=-(k-\ell)(k+\ell+1)$, so that the factor $k-\ell$ cancels. Then Eq.~(\ref{eq:Mcontiguous}) becomes
\begin{align}
z(1-z)\,h_{k+1}' &+ \Bigl(\frac{k+\ell+1}{2}+\frac{k-\ell-1}{2}\,z\Bigr) h_{k+1}
\nonumber\\
&= \frac{k+\ell+1}{2}\,h_{k+2}\,.
\label{eq:apphred}
\end{align}
Let $a=a_{k+1}=(\ell+1-k)/2$ and $b=b_{k+1}=(\ell+2-k)/2$. Then $c-b=(k+\ell+1)/2$, $-a=(k-\ell-1)/2$, and $(a_{k+2},b_{k+2})=(b-1,a)$, so that $h_{k+2}={}_2F_1(a,b-1;c;z)$ by the symmetry of ${}_2F_1$ in its upper parameters. Eq.~(\ref{eq:apphred}) is therefore
\begin{align}
z(1-z)\frac{d}{dz}\,{}_2F_1(a,b;c;z) ={}& (c-b)\,{}_2F_1(a,b-1;c;z)
\nonumber\\
& + (b-c+az)\,{}_2F_1(a,b;c;z)\,,
\label{eq:appDLMF}
\end{align}
which is the contiguous relation 15.5.20 of Ref.~\cite{NIST:DLMF}. It holds for arbitrary $a$, $b$, $c$ and $|z|<1$. This proves Eq.~(\ref{eq:Mcontiguous}).

\textit{Proof 2 (direct).} In Eq.~(\ref{eq:appMdef}), $d\mu/dx=(T^2-r^2)/(r x^2)>0$, with $\mu=-1$ at $x=T-r$ and $\mu=1$ at $x=T+r$. Changing the integration variable to $\mu$, with $x=(T^2-r^2)/(T-r\mu)$, gives
\begin{align}
M_n &= r\,(T^2-r^2)^{1-n}\,I_{n-2}\,,
\nonumber\\
I_m(T,r) &:= \int\limits_{-1}^{1}P_\ell(\mu)\,(T-r\mu)^m\,d\mu\,.
\label{eq:appMmu}
\end{align}
(By the orthogonality of the Legendre polynomials, $I_m=0$ for $0\leq m<\ell$. This is the origin of the factor $(n-2)^{\underline{\ell}}$ in Eq.~(\ref{eq:masterIntegral}). The binomial expansion of $(T-r\mu)^m$ produces the terminating hypergeometric series.) Since $\partial_T I_m=m\,I_{m-1}$, Eq.~(\ref{eq:appMmu}) shows that Eq.~(\ref{eq:Mcontiguous}) is equivalent to
\begin{align}
\left[\ell(\ell+1)-k(k+1)\right] I_k &+ 2k^2\,T\,I_{k-1}
\nonumber\\
&- k(k-1)(T^2-r^2)\,I_{k-2} = 0
\label{eq:appIrec}
\end{align}
(for $k=1$ the last term is absent). Let $w=T-r\mu$ and $'=d/d\mu$. We multiply the Legendre equation $\bigl((1-\mu^2)P_\ell'\bigr)'=-\ell(\ell+1)P_\ell$ by $w^k$ and integrate over $\mu\in[-1,1]$. After two integrations by parts, with no boundary terms because of the factor $1-\mu^2$, we get
\begin{equation}
\ell(\ell+1)\,I_k=-\int\limits_{-1}^{1}P_\ell\,\bigl((1-\mu^2)(w^k)'\bigr)'\,d\mu\,.
\label{eq:appLeg}
\end{equation}
With $r\mu=T-w$ and $r^2(1-\mu^2)=r^2-(T-w)^2$, a direct calculation gives
\begin{align}
\bigl((1-\mu^2)(w^k)'\bigr)' ={}& -k(k+1)\,w^k+2k^2\,T\,w^{k-1}
\nonumber\\
&-k(k-1)(T^2-r^2)\,w^{k-2}\,.
\end{align}
Inserting this into Eq.~(\ref{eq:appLeg}) gives Eq.~(\ref{eq:appIrec}). This proves Eq.~(\ref{eq:Mcontiguous}) again.

The second proof makes the structure of the cancellation explicit. The angular part of $\mathcal{L}_\ell$ supplies $\ell(\ell+1)$ through the Legendre equation, and its radial part, acting on $r^{-k}$, supplies $k(k+1)$. Both meet in the coefficient of the second term of Eq.~(\ref{eq:LofF}).

\section{Second-order sources for an $\ell=4$ seed}
\label{app:l4seed}
In this Appendix we give the analogues of Eqs.~(\ref{eq:Stwotwo}), (\ref{eq:Stwofour}), (\ref{eq:F2}), and (\ref{eq:F4}) for an $\ell=4$ seed. At first order only the $\ell=4$ master scalar is present: $\Phionel$ with $\ell=4$ is given by Eq.~(\ref{eq:Phi1}) with the profile $f_4$, and the first-order $\ell=2$ master scalar vanishes. The ansatz (\ref{eq:LineElement}) couples multipoles, so $\ell=0$ and $\ell=2$ gauge components are needed in addition to the $\ell=4$ ones. We drop the subscript $4$ of $f_4$ and the argument $\ub$. In the outgoing band, the first-order gauge vector compatible with the ansatz (\ref{eq:LineElement}), maximal slicing, and regularity at the center has the following nonvanishing components (the $\ell=4$ analogue of the $\ell=2$ gauge of Ref.~\cite{Rostworowski:2025hvj}):
\begin{widetext}
\begin{align}
\tilde{\xi}^{(\ell=4)}_t ={}& -\frac12 \left( r f^{(5)} + 9 f^{(4)} + 45 \frac{f'''}{r} + 150 \frac{f''}{r^2} + 360 \frac{f'}{r^3} + 630 \frac{f}{r^4} + 630 \frac{f^{(-1)}}{r^5} \right) ,
\nonumber\\
\tilde{\xi}^{(\ell=4)}_u ={}& \frac{1}{2r^2} \left( 48 f' + 33 r f'' + 9 r^2 f''' + r^3 f^{(4)} \right) , \qquad
\xiltwo_u = -\frac{5}{2r^2} \left( 4 f' + r f'' \right) ,
\nonumber\\
\xilzero_r ={}& -\frac{1}{2r^3} \left( 7 f' + 7 r f'' + r^2 f''' \right) ,
\label{eq:xil4seed}
\end{align}
with $\tilde{\xi}^{(\ell)}_r$ for $\ell=2,4$ following from Eq.~(\ref{eq:xilrGaugeCondition}). The second-order sources then contain the multipoles $\ell=0,2,4,6,8$. Their tail-relevant parts (decaying as $1/r^{\ell+2}$ or faster) read
\begin{align}
\Stwo_{2} ={}& \dots + \frac{150}{77}\, \frac{206 f' f^{(6)} - 429 f'' f^{(5)} - 1029 f''' f^{(4)}}{r^{4}}
\nonumber\\
&  + \frac{50}{77}\, \frac{3780 f f^{(6)} + 13872 f' f^{(5)} + 17369 f'' f^{(4)} + 9209 \big(f'''\big)^2}{r^{5}}
\nonumber\\
&  + \frac{50}{77}\, \frac{59885 f f^{(5)} + 196877 f' f^{(4)} + 305140 f'' f''' + 3150 f^{(-1)} f^{(6)}}{r^{6}}
\nonumber\\
&  + \frac{150}{77}\, \frac{199990 f f^{(4)} + 551120 f' f''' + 364489 \big(f''\big)^2 + 16800 f^{(-1)} f^{(5)}}{r^{7}}
\nonumber\\
&  + \frac{50}{11}\, \frac{602115 f f''' + 1279282 f' f'' + 78210 f^{(-1)} f^{(4)}}{r^{8}}
\nonumber\\
&  + \frac{125}{11}\, \frac{1198794 f f'' + 918029 \big(f'\big)^2 + 242460 f^{(-1)} f'''}{r^{9}} + \frac{252000}{11}\, \frac{2059 f f' + 645 f^{(-1)} f''}{r^{10}}
\nonumber\\
&  + \frac{945000}{11}\, \frac{609 f^2 + 613 f^{(-1)} f'}{r^{11}} + \frac{1250235000}{11}\, \frac{f^{(-1)} f}{r^{12}} + \frac{625117500}{11}\, \frac{\big(f^{(-1)}\big)^2}{r^{13}}
\label{eq:Stwotwol4}
\end{align}
\begin{align}
\Stwo_{4} ={}& \dots + \frac{5}{1001}\, \frac{951405 f f^{(5)} + 4248236 f' f^{(4)} + 9710283 f'' f''' + 62370 f^{(-1)} f^{(6)}}{r^{6}}
\nonumber\\
&  + \frac{1}{1001}\, \frac{45116715 f f^{(4)} + 147566407 f' f''' + 109344547 \big(f''\big)^2 + 3679830 f^{(-1)} f^{(5)}}{r^{7}}
\nonumber\\
&  + \frac{3}{143}\, \frac{14032075 f f''' + 31941326 f' f'' + 1739880 f^{(-1)} f^{(4)}}{r^{8}}
\nonumber\\
&  + \frac{18}{143}\, \frac{11050245 f f'' + 8582708 \big(f'\big)^2 + 2185650 f^{(-1)} f'''}{r^{9}} + \frac{17010}{143}\, \frac{39541 f f' + 12290 f^{(-1)} f''}{r^{10}}
\nonumber\\
&  + \frac{1275750}{143}\, \frac{581 f^2 + 582 f^{(-1)} f'}{r^{11}} + \frac{1600300800}{143}\, \frac{f^{(-1)} f}{r^{12}} + \frac{800150400}{143}\, \frac{\big(f^{(-1)}\big)^2}{r^{13}}
\label{eq:Stwofourl4}
\end{align}
\begin{align}
\Stwo_{6} ={}& \dots + \frac{15}{22}\, \frac{67907 f f''' + 227401 f' f'' + 4200 f^{(-1)} f^{(4)}}{r^{8}}
\nonumber\\
&  + \frac{75}{22}\, \frac{80735 f f'' + 71595 \big(f'\big)^2 + 13608 f^{(-1)} f'''}{r^{9}} + \frac{900}{11}\, \frac{13229 f f' + 3864 f^{(-1)} f''}{r^{10}}
\nonumber\\
&  + \frac{75600}{11}\, \frac{186 f^2 + 181 f^{(-1)} f'}{r^{11}} + \frac{30618000}{11}\, \frac{f^{(-1)} f}{r^{12}} + \frac{15309000}{11}\, \frac{\big(f^{(-1)}\big)^2}{r^{13}}
\label{eq:Stwosixl4}
\end{align}
\begin{align}
\Stwo_{8} ={}& \dots + \frac{132300}{143}\, \frac{204 f f' + 43 f^{(-1)} f''}{r^{10}} + \frac{198450}{143}\, \frac{217 f^2 + 192 f^{(-1)} f'}{r^{11}} + \frac{97240500}{143}\, \frac{f^{(-1)} f}{r^{12}} + \frac{48620250}{143}\, \frac{\big(f^{(-1)}\big)^2}{r^{13}}
\label{eq:Stwoeightl4}
\end{align}
All four have the structure (\ref{eq:SisLF}): $\Stwol=\sum_{n=2}^{\ell+1}\tilde{s}_n(\ub)/r^n+\mathcal{L}_\ell[F^{(\ell)}]$, with
\begin{align}
F^{(2)} ={}& \frac{25}{77}\, \frac{-206 f' f^{(5)} + 635 f'' f^{(4)} + 197 \big(f'''\big)^2}{r^{3}} - \frac{25}{154}\, \frac{1890 f f^{(5)} + 4737 f' f^{(4)} + 4900 f'' f'''}{r^{4}}
\nonumber\\
&  - \frac{25}{308}\, \frac{40096 f f^{(4)} + 104142 f' f''' + 63125 \big(f''\big)^2 + 2520 f^{(-1)} f^{(5)}}{r^{5}}
\nonumber\\
&  - \frac{25}{11}\, \frac{10401 f f''' + 21526 f' f'' + 1020 f^{(-1)} f^{(4)}}{r^{6}}
\nonumber\\
&  - \frac{25}{22}\, \frac{101442 f f'' + 76681 \big(f'\big)^2 + 17100 f^{(-1)} f'''}{r^{7}} - \frac{750}{11}\, \frac{5569 f f' + 1635 f^{(-1)} f''}{r^{8}}
\nonumber\\
&  - \frac{11250}{11}\, \frac{399 f^2 + 403 f^{(-1)} f'}{r^{9}} - \frac{9922500}{11}\, \frac{f^{(-1)} f}{r^{10}} - \frac{4961250}{11}\, \frac{\big(f^{(-1)}\big)^2}{r^{11}}
\label{eq:F2l4}
\end{align}
\begin{align}
F^{(4)} ={}& -\frac{1}{2002}\, \frac{889035 f f^{(4)} + 3359201 f' f''' + 3175541 \big(f''\big)^2 + 62370 f^{(-1)} f^{(5)}}{r^{5}}
\nonumber\\
&  - \frac{1}{286}\, \frac{888180 f f''' + 2225401 f' f'' + 80190 f^{(-1)} f^{(4)}}{r^{6}}
\nonumber\\
&  - \frac{1}{286}\, \frac{3998385 f f'' + 3096848 \big(f'\big)^2 + 619650 f^{(-1)} f'''}{r^{7}} - \frac{1215}{286}\, \frac{10159 f f' + 2900 f^{(-1)} f''}{r^{8}}
\nonumber\\
&  - \frac{18225}{143}\, \frac{357 f^2 + 358 f^{(-1)} f'}{r^{9}} - \frac{14288400}{143}\, \frac{f^{(-1)} f}{r^{10}} - \frac{7144200}{143}\, \frac{\big(f^{(-1)}\big)^2}{r^{11}}
\label{eq:F4l4}
\end{align}
\begin{align}
F^{(6)} ={}& -\frac{15}{308}\, \frac{63707 f f'' + 81847 \big(f'\big)^2 + 4200 f^{(-1)} f'''}{r^{7}} - \frac{15}{11}\, \frac{8629 f f' + 1995 f^{(-1)} f''}{r^{8}}
\nonumber\\
&  - \frac{1575}{11}\, \frac{96 f^2 + 91 f^{(-1)} f'}{r^{9}} - \frac{340200}{11}\, \frac{f^{(-1)} f}{r^{10}} - \frac{170100}{11}\, \frac{\big(f^{(-1)}\big)^2}{r^{11}}
\label{eq:F6l4}
\end{align}
\begin{align}
F^{(8)} ={}& -\frac{3675}{143}\, \frac{161 f^2 + 86 f^{(-1)} f'}{r^{9}} - \frac{1620675}{143}\, \frac{f^{(-1)} f}{r^{10}} - \frac{1620675}{286}\, \frac{\big(f^{(-1)}\big)^2}{r^{11}}
\label{eq:F8l4}
\end{align}
\end{widetext}
As for the quadrupole seed, the coefficients of $F^{(\ell)}$ follow from matching Eq.~(\ref{eq:LofF}) to the source from the highest power of $1/r$ down, and the consistency condition at $n=\ell+2$ is satisfied identically for each $\ell$. The functions $F^{(\ell)}$ are local in the seed. For $\int f_4\,dz=0$ they are compactly supported, so there are no second-order tails for an $\ell=4$ seed. We have verified the same structure for the coupling of the $\ell=2$ and $\ell=4$ seeds ($\ell=2,4,6$; not listed here).

\section{Third-order precise initial data}
\label{app:3rdOID}
In this Appendix we give explicitly all the details necessary to obtain the third-order precise Brill-type initial data generated by the seed function (\ref{eq:TSseed}). In particular, $\hhtwolzero_{rr}$ and the nonlinear correction terms $\Qil$, entering Eqs.~(\ref{eq:xitwofouru})--(\ref{eq:xithreetwou}) and calculated for the seed (\ref{eq:TSseed}), read
\begin{widetext}
\allowdisplaybreaks
\begin{align}
\left. \hhtwolzero_{rr} \right|_{t=0} ={}& 63 \sqrt{\frac{\pi}{2}}\, \sigma \erf\bigl(\sqrt{2}\, r/\sigma\bigr) + \frac{144 \sigma^4}{r^3}
 + e^{-r^2/\sigma^2} \left( -\frac{288 \sigma^4}{r^3} + \frac{1536 r^3}{5 \sigma^2} - \frac{288 \sigma^2}{r} - \frac{1728 r}{5} \right)
\nonumber\\
&+ e^{-2 r^2/\sigma^2} \left( \frac{2688 r^7}{5 \sigma^6} - \frac{6048 r^5}{5 \sigma^4} + \frac{144 \sigma^4}{r^3} - \frac{648 r^3}{5 \sigma^2} + \frac{288 \sigma^2}{r} + \frac{1818 r}{5} \right) \,,
\\
\left. \Qtwotwo \right|_{t=0} ={}& \frac{64\, e^{-r^2/\sigma^2}}{7 \sigma^4} \left( -16 r^4 + 39 r^2 \sigma^2 + 33 \sigma^4 \right)
\nonumber\\
&- \frac{64\, e^{-2 r^2/\sigma^2}}{7 \sigma^8} \left( 56 r^8 - 224 r^6 \sigma^2 + 120 r^4 \sigma^4 + 72 r^2 \sigma^6 + 33 \sigma^8 \right) \,,
\\
\left. \Qtwofour \right|_{t=0} ={}& \frac{512\, e^{-r^2/\sigma^2}}{175 \sigma^4} \left( r^4 - 2 r^2 \sigma^2 - 6 \sigma^4 \right)
\nonumber\\
&+ \frac{256\, e^{-2 r^2/\sigma^2}}{175 \sigma^8} \left( 7 r^8 - 28 r^6 \sigma^2 + 8 r^4 \sigma^4 + 16 r^2 \sigma^6 + 12 \sigma^8 \right) \,,
\\
\left. \Qthreetwo \right|_{t=0} ={}& \frac{2}{105} \left( -\frac{11025 \sqrt{2 \pi}\, \sigma^3}{r^3} \erf\bigl(\sqrt{2}\, r/\sigma\bigr) + 7040 \Ei\bigl(-2 r^2/\sigma^2\bigr) - 7040 \Ei\bigl(-r^2/\sigma^2\bigr) - \frac{73696 \sigma^6}{r^6} \right)
\nonumber\\
&+ \frac{e^{-r^2/\sigma^2}}{105 r^6 \sigma^8} \Bigl[ -4410 \sqrt{2 \pi}\, r^3 \sigma^5 \left( 2 r^6 - 4 r^4 \sigma^2 - 5 r^2 \sigma^4 - 5 \sigma^6 \right) \erf\bigl(\sqrt{2}\, r/\sigma\bigr)
\nonumber\\
&\qquad - 1408 r^6 \left( 16 r^8 - 107 r^6 \sigma^2 + 103 r^4 \sigma^4 + 10 r^2 \sigma^6 + 10 \sigma^8 \right) \Ei\bigl(-2 r^2/\sigma^2\bigr)
\nonumber\\
&\qquad + 1408 r^6 \left( 16 r^8 - 107 r^6 \sigma^2 + 103 r^4 \sigma^4 + 10 r^2 \sigma^6 + 10 \sigma^8 \right) \Ei\bigl(-r^2/\sigma^2\bigr)
\nonumber\\
&\qquad + 8 \sigma^4 \left( -32064 r^{10} + 66172 r^8 \sigma^2 + 90007 r^6 \sigma^4 + 68615 r^4 \sigma^6 + 43512 r^2 \sigma^8 + 43512 \sigma^{10} \right) \Bigr]
\nonumber\\
&- \frac{8\, e^{-2 r^2/\sigma^2}}{105 r^6 \sigma^8} \left( 129024 r^{14} - 512192 r^{12} \sigma^2 + 134496 r^{10} \sigma^4 + 259448 r^8 \sigma^6 + 249668 r^6 \sigma^8 \right.
\nonumber\\
&\qquad \left. {}+ 142207 r^4 \sigma^{10} + 63504 r^2 \sigma^{12} + 31752 \sigma^{14} \right)
\nonumber\\
&- \frac{16\, e^{-3 r^2/\sigma^2}}{105 r^6 \sigma^{12}} \left( 129024 r^{18} - 713856 r^{16} \sigma^2 + 968952 r^{14} \sigma^4 - 116170 r^{12} \sigma^6 - 33992 r^{10} \sigma^8 \right.
\nonumber\\
&\qquad \left. {}- 90280 r^8 \sigma^{10} - 69775 r^6 \sigma^{12} - 30916 r^4 \sigma^{14} - 9996 r^2 \sigma^{16} - 3332 \sigma^{18} \right) \,,
\\
\left. \Qthreefour \right|_{t=0} ={}& {-}\frac{45056}{875} \left( \Ei\bigl(-2 r^2/\sigma^2\bigr) - \Ei\bigl(-r^2/\sigma^2\bigr) \right)
\nonumber\\
&+ \frac{64\, e^{-r^2/\sigma^2}}{28875 r^2 \sigma^8} \Bigl[ 1936 r^2 \left( r^8 - 8 r^6 \sigma^2 + 6 r^4 \sigma^4 + 12 r^2 \sigma^6 + 12 \sigma^8 \right) \Ei\bigl(-2 r^2/\sigma^2\bigr)
\nonumber\\
&\qquad - 1936 r^2 \left( r^8 - 8 r^6 \sigma^2 + 6 r^4 \sigma^4 + 12 r^2 \sigma^6 + 12 \sigma^8 \right) \Ei\bigl(-r^2/\sigma^2\bigr)
\nonumber\\
&\qquad - \sigma^4 \left( -23388 r^6 + 29675 r^4 \sigma^2 + 159854 r^2 \sigma^4 + 120171 \sigma^6 \right) \Bigr]
\nonumber\\
&+ \frac{512\, e^{-2 r^2/\sigma^2}}{28875 r^2 \sigma^8} \left( 13440 r^{10} - 50264 r^8 \sigma^2 - 7158 r^6 \sigma^4 + 34531 r^4 \sigma^6 + 53996 r^2 \sigma^8 + 21144 \sigma^{10} \right)
\nonumber\\
&+ \frac{64\, e^{-3 r^2/\sigma^2}}{28875 r^2 \sigma^{12}} \left( 215040 r^{14} - 1128720 r^{12} \sigma^2 + 1280124 r^{10} \sigma^4 + 172166 r^8 \sigma^6 + 52738 r^6 \sigma^8 \right.
\nonumber\\
&\qquad \left. {}- 203067 r^4 \sigma^{10} - 200924 r^2 \sigma^{12} - 48981 \sigma^{14} \right) \,,
\\
\left. \Qthreesix \right|_{t=0} ={}& {-}\frac{128\, e^{-r^2/\sigma^2}}{13475 r^2 \sigma^4} \left( 32 r^6 + 169 r^4 \sigma^2 - 384 r^2 \sigma^4 - 2796 \sigma^6 \right)
\nonumber\\
&- \frac{2048\, e^{-2 r^2/\sigma^2}}{13475 r^2 \sigma^8} \left( 28 r^{10} - 84 r^8 \sigma^2 - 108 r^6 \sigma^4 + 27 r^4 \sigma^6 + 240 r^2 \sigma^8 + 192 \sigma^{10} \right)
\nonumber\\
&- \frac{128\, e^{-3 r^2/\sigma^2}}{13475 r^2 \sigma^{12}} \left( 896 r^{14} - 3504 r^{12} \sigma^2 + 28 r^{10} \sigma^4 + 4062 r^8 \sigma^6 + 2990 r^6 \sigma^8 \right.
\nonumber\\
&\qquad \left. {}+ 383 r^4 \sigma^{10} - 936 r^2 \sigma^{12} - 276 \sigma^{14} \right) \,.
\end{align}
Then, integrating Eqs.~(\ref{eq:xitwofouru})--(\ref{eq:xithreefouru}), we get
\begin{align}
\left. \xitwofour_u \right|_{t=0} ={}& {-}\frac{94 \sigma^4}{25 r^2}
 + \frac{2}{175}\, e^{-2 r^2/\sigma^2} \left( -\frac{112 r^8}{\sigma^6} + \frac{460 r^4}{\sigma^2} - \frac{119 \sigma^4}{r^2} + 242 r^2 - 238 \sigma^2 \right)
\nonumber\\
&- \frac{128\, e^{-r^2/\sigma^2}}{175 r^2 \sigma^2} \left( r^6 + 4 r^4 \sigma^2 - 7 r^2 \sigma^4 - 7 \sigma^6 \right) \,,
\\
\left. \xitwotwo_u \right|_{t=0} ={}& \frac{1}{30 r^2 \sigma^2} \left( 176 r^6 \Ei\bigl(-2 r^2/\sigma^2\bigr) - 176 r^6 \Ei\bigl(-r^2/\sigma^2\bigr) + 1428 r^2 \sigma^4 + 47 \sigma^6 \right)
\nonumber\\
&+ \frac{8\, e^{-r^2/\sigma^2}}{105 r^2 \sigma^2} \left( 480 r^6 - 47 r^4 \sigma^2 - 1456 r^2 \sigma^4 - 28 \sigma^6 \right)
\nonumber\\
&+ e^{-2 r^2/\sigma^2} \left( \frac{64 r^8}{\sigma^6} - \frac{112 r^6}{\sigma^4} - \frac{2746 r^4}{35 \sigma^2} + \frac{17 \sigma^4}{30 r^2} + \frac{1811 r^2}{105} + \frac{187 \sigma^2}{3} \right) \,,
\\
\left. \xitwozero_r \right|_{t=0} ={}& \frac{1}{600 r^3 \sigma^2} \Bigl[ 9450 \sqrt{2 \pi}\, r^3 \sigma^3 \erf\bigl(\sqrt{2}\, r/\sigma\bigr) - 1760 r^6 \Ei\bigl(-r^2/\sigma^2\bigr) + 60480 r^4 \sigma^2 \Ei\bigl(-r^2/\sigma^2\bigr)
\nonumber\\
&\qquad + 160 \left( 11 r^6 - 378 r^4 \sigma^2 \right) \Ei\bigl(-2 r^2/\sigma^2\bigr) - 14280 r^2 \sigma^4 + 11129 \sigma^6 \Bigr]
\nonumber\\
&+ \frac{4\, e^{-r^2/\sigma^2}}{75 r^3} \left( 1049 r^4 + 331 r^2 \sigma^2 - 689 \sigma^4 \right)
\nonumber\\
&+ \frac{e^{-2 r^2/\sigma^2}}{600 r^3 \sigma^4} \left( 30912 r^8 - 43008 r^6 \sigma^2 - 19364 r^4 \sigma^4 + 3478 r^2 \sigma^6 + 10919 \sigma^8 \right) \,,
\\
\left. \xithreesix_u \right|_{t=0} ={}& \frac{16}{654885 r^4 \sigma^6} \left( 11664 r^{12} \Ei\bigl(-3 r^2/\sigma^2\bigr) - 11664 r^{12} \Ei\bigl(-2 r^2/\sigma^2\bigr) + 249913 \sigma^{12} \right)
\nonumber\\
&+ \frac{16\, e^{-r^2/\sigma^2}}{13475 r^4 \sigma^2} \left( 64 r^8 + 1074 r^6 \sigma^2 + 4029 r^4 \sigma^4 - 8019 r^2 \sigma^6 - 8019 \sigma^8 \right)
\nonumber\\
&+ \frac{16\, e^{-2 r^2/\sigma^2}}{13475 r^4 \sigma^6} \left( 448 r^{12} + 1560 r^{10} \sigma^2 - 2508 r^8 \sigma^4 - 8724 r^6 \sigma^6 - 3486 r^4 \sigma^8 + 5346 r^2 \sigma^{10} + 2673 \sigma^{12} \right)
\nonumber\\
&+ \frac{16\, e^{-3 r^2/\sigma^2}}{3274425 r^4 \sigma^{10}} \left( 145152 r^{16} + 182304 r^{14} \sigma^2 - 747288 r^{12} \sigma^4 - 1198152 r^{10} \sigma^6 + 93690 r^8 \sigma^8 \right.
\nonumber\\
&\qquad \left. {}+ 862506 r^6 \sigma^{10} + 415629 r^4 \sigma^{12} + 148539 r^2 \sigma^{14} + 49513 \sigma^{16} \right) \,,
\\
\left. \xithreefour_u \right|_{t=0} ={}& \frac{1}{49116375 r^4 \sigma^6} \Bigl[ -19683 r^{10} \left( 320 r^2 - 12199 \sigma^2 \right) \Ei\bigl(-3 r^2/\sigma^2\bigr)
\nonumber\\
&\qquad + 23328 r^6 \left( 270 r^6 - 11847 r^4 \sigma^2 - 33880 \sigma^6 \right) \Ei\bigl(-2 r^2/\sigma^2\bigr)
\nonumber\\
&\qquad + 88209 r^6 \sigma^2 \left( 411 r^4 + 8960 \sigma^4 \right) \Ei\bigl(-r^2/\sigma^2\bigr)
 - 4 \sigma^{10} \left( 1058829409 r^2 + 33738255 \sigma^2 \right) \Bigr]
\nonumber\\
&+ \frac{e^{-r^2/\sigma^2}}{202125 r^4 \sigma^6} \Bigl[ -216832 r^6 \left( r^6 - 15 r^2 \sigma^4 - 15 \sigma^6 \right) \Ei\bigl(-2 r^2/\sigma^2\bigr)
\nonumber\\
&\qquad + 216832 r^6 \left( r^6 - 15 r^2 \sigma^4 - 15 \sigma^6 \right) \Ei\bigl(-r^2/\sigma^2\bigr)
\nonumber\\
&\qquad + \sigma^4 \left( -2470263 r^8 - 12542329 r^6 \sigma^2 + 14462850 r^4 \sigma^4 + 40367250 r^2 \sigma^6 + 866052 \sigma^8 \right) \Bigr]
\nonumber\\
&- \frac{4\, e^{-2 r^2/\sigma^2}}{202125 r^4 \sigma^6} \left( 1505280 r^{12} + 361208 r^{10} \sigma^2 - 7269944 r^8 \sigma^4 - 7780514 r^6 \sigma^6 \right.
\nonumber\\
&\qquad \left. {}+ 5127600 r^4 \sigma^8 + 7173507 r^2 \sigma^{10} + 72171 \sigma^{12} \right)
\nonumber\\
&- \frac{e^{-3 r^2/\sigma^2}}{49116375 r^4 \sigma^{10}} \left( 1950842880 r^{16} - 3736938240 r^{14} \sigma^2 - 4140787392 r^{12} \sigma^4 \right.
\nonumber\\
&\qquad + 784333152 r^{10} \sigma^6 + 5009993433 r^8 \sigma^8 + 3294641853 r^6 \sigma^{10} - 1751135286 r^4 \sigma^{12}
\nonumber\\
&\qquad \left. {}- 1452832690 r^2 \sigma^{14} + 5347404 \sigma^{16} \right) \,,
\end{align}
and finally, $\left. \xithreetwo_u \right|_{t=0}$ is found by numerical integration of Eq.~(\ref{eq:xithreetwou}).
\end{widetext}

\bibliographystyle{apsrev4-2}
\bibliography{nonlinear_gravitational_tails}

\end{document}